\documentclass[manuscript, nonacm]{acmart}

\usepackage[utf8]{inputenc}
\usepackage{CJKutf8}
\usepackage{enumitem}
\usepackage{subcaption}   %
\usepackage{makecell}

\newcommand{\system}[0]{Spot}

\newcounter{requirement}
\newcommand{\thedesigncriterion}{R\arabic{requirement}}
\newcommand{\dc}[1]{%
  \refstepcounter{requirement}%
  {\textbf{\thedesigncriterion: #1}}%
}

\AtBeginDocument{%
  }

\begin{document}

\title{Spot: Coupled Document and Affinity Diagram Views for Inductive Qualitative Data Analysis, with or without AI}

\author{Max Henry}
\email{max.henry@umontreal.ca}
\affiliation{%
  \department{Department of Computer Science and Operations Research (DIRO)}
  \institution{Université de Montréal}
  \city{Montréal}
  \state{Quebec}
  \country{Canada}
}

\author{Hasibur Rahman}
\email{rahman.has@northeastern.edu}
\affiliation{%
  \institution{Northeastern University}
  \city{Boston}
  \state{Massachusetts}
  \country{United States}
}

\author{Smit Desai}
\email{sm.desai@northeastern.edu}
\affiliation{%
  \institution{Northeastern University}
  \city{Boston}
  \state{Massachusetts}
  \country{United States}
}

\author{Elena L. Glassman}
\email{glassman@seas.harvard.edu}
\affiliation{%
  \department{Computer Science}
  \institution{Harvard University}
  \city{Cambridge}
  \state{Massachusetts}
  \country{United States}
}

\author{Ian Arawjo}
\email{ian.arawjo@umontreal.ca}
\affiliation{%
  \department{Department of Computer Science and Operations Research (DIRO)}
  \institution{Université de Montréal}
  \city{Montréal}
  \state{Quebec}
  \country{Canada}
}

\renewcommand{\shortauthors}{Henry et al.}

\begin{abstract}
  Whether AI has a role to play in interpretivist, inductive qualitative research remains hotly contested. We present \system{}, a system that couples document and affinity diagramming views for inductive qualitative coding, grounded in methodologies of grounded theory, affinity diagramming, and reflexive thematic analysis. We use \system{} to explore how AI might support interpretivist workflows while remaining subordinate to human meaning-making. A controlled, mixed-methods study comparing \system{} with subordinate AI features to proactive-AI and non-AI ablations finds that subordinate AI is associated with a greater sense of ownership, control, understanding, and diversity of themes across qualitative researchers, compared to proactive AI. Participant reactions to AI also appear associated with beliefs about the centrality of labor to inductive analysis. Ultimately, we argue that subordinate AI---acting as a support that directs attention and double-checks analyst work---can have minimal impact on interpretive integrity. We analyze our study data using \system{} itself. %
\end{abstract}

\maketitle

\section{Introduction}

In December 2025, over 400 researchers signed a letter rejecting any use of AI when conducting qualitative research~\cite{werejectuseaiqual}. %
The letter caused a stir. By March 2026, over 100 researchers signed a counter-letter, published in the same journal, \textit{Qualitative Inquiry}, calling the first letter an ``absolutist,'' reactionary position which  ``reinforce[s] a problematic binary framing between pro- versus anti-AI''~\cite{friese2026beyondbinary}. While acknowledging the first letter's concerns that researchers from technical fields are increasingly ``delegat[ing] interpretative authority to GenAI... [and] mechaniz[ing] the thematic analysis process''---i.e., losing the reflexivity at the heart of interpretivist qualitative research---the authors remain open to more thoughtful, careful integrations: ``Rejecting [AI] in its entirety risks closing off methodological evolution, misunderstanding current practices, and isolating qualitative research from broader epistemic developments''~\cite{friese2026beyondbinary}. A similar response by \citet{greenhalgh2026} %
raised the question of what a ``subordinate'' AI for qualitative analysis might look like: \textit{``How might we meaningfully distinguish between AI-led analytic practices that displace interpretation and human-led practices in which AI is strictly subordinate?''} Yet, a 2026 survey concluded that this question remains difficult to address, since few studies pit varying degrees of AI assistance in Qualitative Data Analysis (QDA) against each other:
``We lack head-to-head trials comparing AI-assisted and human-only analysis on the same datasets with blinded outcome evaluation''~\cite[p. 4]{gupta2026genAIinqualresearch}.

In this paper, we present one such study, alongside a theory-grounded QDA interface, \system{}, that couples an affinity diagramming and document reader view to support inductive qualitative analysis workflows---with or without AI. This tool addresses a coding-diagram gap in existing QDA tools pointed out by \citet{marathe2018codingqualitative} and operates in a bi-directional manner akin to systems like Sketch-n-Sketch~\cite{sketchnsketch}. It also provides features like journaling, history, and memo notes to explicitly support reflexivity. %

To lay a solid foundation for both our tool and inquiry, and respond to complaints that HCI systems researchers are misrepresenting interpretivist qualitative methodologies~\cite[p. 2]{friese2026coding}, we ground \system{} in a comparative analysis of three major methodologies---grounded theory~\cite{charmaz2006constructing}, affinity diagramming~\cite{kawakita1973kj}, and reflexive thematic analysis~\cite{braun2021thematic}---from which we derive a set of system requirements for the baseline, non-AI \system{} system. We then integrate two forms of AI assistance: (1) subordinate AI, where the user leads the analysis and AI serves to double-check and assist them, and (2) proactive AI, which adapts a previously validated, recent system as a control~\cite{sharma2025details}. %

In a controlled, mixed-methods study (N=18), we compare how qualitative researchers use these varying degrees of AI integration to perform reflexive thematic analysis. We find that using Subordinate AI leads to higher perceived ownership, control, and positive agency than Proactive AI, with no significant differences from the no-AI Baseline condition. Additionally, we observed that qualitative analyses with Subordinate AI produce higher semantic diversity among researchers than Proactive AI. Our qualitative findings help contextualize these results. Researchers found Proactive AI overwhelming, with the suggested codes and themes outpacing their ability to engage, leaving them feeling less involved in the analyses. In contrast, subordinate AI encouraged researchers to revisit the evidence and reconsider theme development. Responses on automation also reflected different views on the role of labor in inductive analysis: for some, coding is a form of summarization that could reasonably be assigned to AI, whereas others see the labor itself as central to interpretation. Moreover, there were no significant differences in reported workload across conditions. In the Proactive AI condition, effort spent coding and grouping was replaced by reviewing the AI output. 

Our results provide a practical answer to Greenhalgh's question about how to distinguish AI-driven practices that replace human interpretation from those in which AI remains subordinate~\cite {greenhalgh2026}. Rather than producing an analysis for humans to examine, the AI can provide a new perspective by highlighting potentially relevant evidence and discrepancies that may appear in the researcher's evolving interpretation. We also examine the value and tensions associated with this kind of assistance by reflecting on our use of \system{} to analyze data from our own qualitative study. These accounts suggest that AI might help humans make sense of meaning without taking the lead and without offering unwelcome ``efficiencies,'' while keeping responsibility for interpretation—and reflexivity—with the researcher.  %

\section{Related Work} \label{sec:related}

\subsection{Interpretivist Critique of GenAI Pipelines}
Overall, prior systems work at the intersection of AI and qualitative research can have limited concrete engagement with interpretivist qualitative methodologies~\cite{de2024performing, deiner2024large, goyanes2025thematic,flanders2025ai,anakok2025leveraging,chen2026computational, katz2026thematic, SchmittGTT}. While authors use terms like qualitative coding, \citet{friese2026coding} points out that ``closer examination reveals that they often bypass the very practices that define interpretive, in-depth qualitative work,'' calling these approaches ``classification
proxies'' that ``adopt an engineering mindset\ldots [to] flatten [qualitative methods] into labeling exercises'' that ignore ``interpretation, reflexivity, and transparency''%
~\cite[p. 1-2]{friese2026coding}. The interpretivist method is instead distinguished by ``%
the emergence of insight through repeated immersion, reflection, memoing, and reconfiguration'' where ``[a]nalysts shift between inductive openness and
deductive structure''~\cite[p. 2]{friese2026coding}.
\citet{timmermans2026ai} argue that this approach is necessary for abduction and the surprise that drives theory-rich analysis, which they contend GenAI cannot provide.

The common systems approach is to develop an automation pipeline, however one that attempts to leverage a principled inductive approach---resembling reflexivity---to analysis. \citet{de2024performing} was among the first to do so, explicitly applying the steps of Clarke and Braun's reflexive thematic analysis~\cite{braun2021thematic} as a series of LLM prompts in what the author framed as a \textit{provocation}. Many other such systems followed~\cite{deiner2024large, katz2026thematic, SchmittGTT, anakok2025leveraging, goyanes2025thematic, flanders2025ai, wu2026squid}. This approach has seen criticism from the interpretivist community~\cite{werejectuseaiqual} including a \textit{pro forma} reproduction of the method for direct scrutiny~\cite{jowsey2025frankenstein}. Regardless, its defenders continue to pursue this work as principled~\cite{de2026can, de2026we}. 

\citet{friese2026coding} argues that HCI systems work, among other technical computing fields, may have contributed to the consternation that led to the 2025 AI rejection letter. Upon reviewing the literature, we did discover some HCI papers that may be examples of what Friese terms ``qualitative positivism''~\cite{friese2026coding}, or reducing qualitative coding to an automated pipeline that the AI leads and the human double-checks. %
For instance, \citet{sharma2025details} propose a system that regularly solicits user review and works initially with the user to develop a research question prior to automated coding; however, though it claims to support RTA and cites Clarke \& Braun, it omits reflexive practices like familiarization notes and journaling. Recently, \citet{rigby2026reflexivethematicanalysishci} show that when HCI scholars cite Braun \& Clarke, they are more often performing \textit{thematic analysis} than RTA. So too may practices like Kawakita's affinity diagramming~\cite{iba2017kj, kawakita1973kj} be misconstrued: glancing at titles alone, SQuID~\cite{wu2026squid} claims to support affinity diagramming; %
however, it presents a static, sequential list that does not actually show spatialized notes in an affinity diagram; data cannot be directly manipulated for interactive sensemaking; and it largely focuses on automating thematic analysis.  
Thus, some HCI-developed AI for QDA systems appear to treat initial coding and thematic clustering as something to be automated away~\cite{pi2026bridging}, which may stifle opportunities for interpretivism and diversity of the resulting analyses.

However, there \textit{are} HCI works that take a less automated approach. \citet{gao2024collabcoder} supplements a collaborative workflow for teams with regular opportunities for AI-augmentation, including open-code suggestions, the option to group codes automatically, and LLM assistance in reaching consensus. Reflexis is explicitly made to support reflection in thematic analysis among pairs of researchers via LLM integrations such as in-situ reflection prompts~\cite{ye2026reflexis}. However, neither of these works explicitly compares degrees of AI assistance against a baseline, no-AI condition, with the underlying interface controlled for. A recent review concluded that such studies are sorely missing~\cite{gupta2026genAIinqualresearch}, and without them, it is hard to address how having AI features impacts researchers doing inductive QDA, compared to without AI.

\subsection{What is at Stake: Engagement, Ownership, and Homogenization}
AI for QDA debates raise the question of what is at stake by accepting \textit{some} automation in QDA workflows. The answer may lie in the claim to reflexivity's practical value, as \citet{timmermans2026ai} suggest that distancing oneself from the text robs the researcher of surprise, which is key to abduction. Indeed intelligent assistance has been associated with reduced cognitive engagement in the task~\cite{kosmyna2025your}. Interestingly, early debates in computer use for QDA raised similar concerns~\cite{buston1997qualdebatescomputers}, which we return to in \S\ref{sec:history}.

Disengagement may affect the quality of the research~\cite{schroeder2025llmsqualresearch}. First, it may affect ownership---users may be led into a false sense of authorship over an analysis that is not truly theirs; what has been identified as the AI Ghost-Writer effect~\cite{draxler2024ai}. %
Working with LLMs may also homogenize ideas:  \citet{bellemare2026divergent} found that while individual LLMs can outperform most humans in a creative ideation task, models were highly repetitive across iterations; which suggests  that if several people use the same tool, they may converge to the same result. \citet{anderson2024homogenization} found this homogenization effect at the group level:~participants who ideated collaboratively with ChatGPT produced less semantically diverse ideas than those using a non-AI creativity aid. The opposite trend is harder to track---there is precedent for increased creativity in collaboration with others~\cite{mainemelis2015creative} and some evidence that imposed task-switching leads to more creative outcomes~\cite{LU201763}.

Researchers have explicitly expressed these concerns about qualitative analysis. Interviewing qualitative researchers, \citet{schroeder2025llmsqualresearch} found them anxious about LLM-use distancing researchers from their data, and LLMs tacitly imposing their own interpretation, leading to one ``hegemonic way of seeing.'' 

\subsection{Subordination and Forcing Functions}
These phenomena rhyme with what has already been posited as a problem, and ostensible solution, for GenAI's integration into QDA. Researchers advocating for a middle path regularly invoke the notion of subordination---that a researcher working with AI must remain in the lead of the analysis, and retain (true) ownership~\cite{mendoza2026inrelation, greenhalgh2026, puranik2025not, friese2026beyondbinary, friese2026coding}. Tensions between automation and ownership are not new. \citet{buston1997qualdebatescomputers} warns that software must remain a tool and not something that ``ensnares'' the researcher. The difference now being that LLM-assistance is arguably more insidious, as people may be ``ensnared'' without owning up to it~\cite{draxler2024ai}.

Several proposals describe what subordination might look like. \citet{greenhalgh2026} posits that as long as humans are the interpretive authority, GenAI could support analysis in the way that other, benign tools have been known to extend cognition for years~\cite{hollan2000distributed}, and proposes the notion of ``co-reflexivity,'' a constructive dialogue with GenAI in the qualitative analysis process, in which the researcher remains ``agentic, interpretive and accountable.'' Reviewing the rejection letter and its reactions,~\citet{nguyen2026navigating} argue for a \textit{methodologically congruent} approach to AI use in QDA, concluding: ``[T]he question should not simply be whether GenAI should be accepted or rejected... but how qualitative communities can collectively develop
context-sensitive, ethical, power-attentive, and methodologically reflexive ways of engaging'' with AI (p. 29). These proposals, however, provide no practical implementations into how a subordinate AI for QDA might be achieved.

\subsection{Spatial Sensemaking and QDA Tools}

Although proprietary QDA tools offer features for qualitative coding, Marathe \& Toyama found that they were surprisingly poorly suited to \textit{inductive} code development of the kind found in grounded theory %
\cite[p. 4]{marathe2018codingqualitative}. A central pain point was the inability to spatially organize codes within the software, causing researchers to export codes to physically diagram them on their walls or use cells in spreadsheets out of frustration: ``[A]ll participants valued this ability to arrange their codes visually, but this too is not supported in QDA tools''~\cite[p. 4]{marathe2018codingqualitative}. 
Although QDA tools have visualizations (e.g., \textit{ATLAS.ti}'s networks, \textit{MAXQDA}'s Creative Coding, and \textit{NVivo}'s mind maps), they overwhelmingly focus on plotting codes once established, e.g., in word cloud or bar chart views; no QDA tool offers bidirectional movements of data across affinity diagrams and qualitative coding in a document view. A related concern was the level of hierarchical relationships allowed, with researchers wishing for higher-order relations: ``No QDA suite allows users to spatially organize codes into
classes beyond a simple parent-child hierarchy''~\cite[p. 5]{marathe2018codingqualitative}. These are important omissions, since hierarchically materializing codes in a physical space during inductive qualitative research is strongly recommended by Charmaz~\cite{charmaz2006constructing}, Kawakita~\cite{kawakita1973kj}, and Braun \& Clarke~\cite{braun2021thematic}---three of the most prominent inductive methodologies in qualitative research. 

There are some related systems which are not explicitly for QDA. \citet{tashman2011liquidtext} offers a coupled reader and canvas view for sensemaking where excerpts are coupled to graphical representations; however, the software is not designed for QDA, and therefore does not facilitate explicit hierarchical groupings nor reflexivity. Garden of Papers~\cite{ma2025garden} facilitates the connection of papers through citation chains, but has no mechanism for organizing coded, grounded excerpts. Likewise, Sensecape~\cite{suh2023sensecape} permits a canvas-based manipulation of a dialogue with an LLM assistant, but without explicit connection to ground text or induction.

\section{Comparison and Review of Grounded Theory, Affinity Diagramming, and Reflexive Thematic Analysis} \label{sec:theory}

\begin{figure*}
    \centering
    \includegraphics[width=\linewidth]{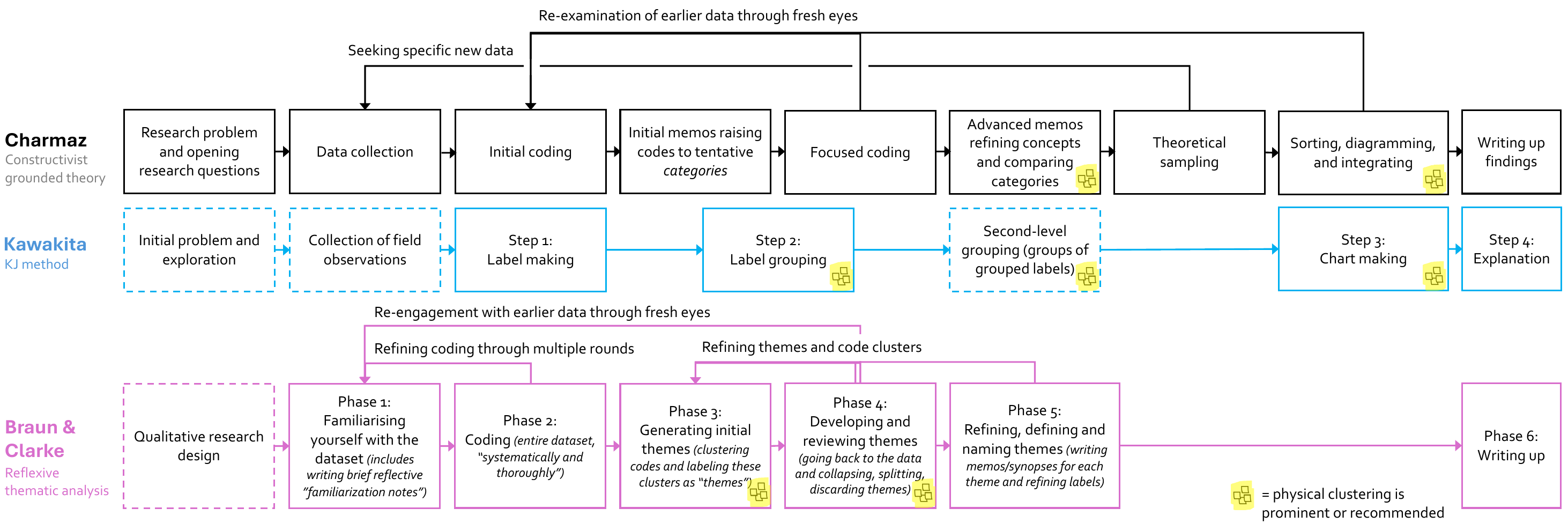}
    \caption{Process models of Charmaz's grounded theory~\cite{charmaz2006constructing}, Kawakita's KJ method~\cite{kawakita1973kj}, and Braun \& Clarke's reflexive thematic analysis~\cite{braun2021thematic}, with similar steps vertically aligned. Steps extracted from texts~\cite{charmaz2006constructing, kawakita1973kj, braun2021thematic} and use authors' terms. Key differences are Kawakita's emphasis on physical clustering, and Charmaz's and Braun \& Clarke's explicit reflexivity. %
    Both Kawakita and Braun \& Clarke view initial code creation as a systematic, full-dataset pass, whereas Charmaz encourages iterative data collection guided by emerging insights (``theoretical sampling'').} %
    \Description{Flowchart with three parallel rows of connected boxes, one per method: Charmaz's grounded theory (top), Kawakita's KJ method (middle), and Braun and Clarke's reflexive thematic analysis (bottom). Equivalent steps are vertically aligned, arrows loop back to earlier steps, and a sticky-note icon marks steps involving physical clustering.}
    \label{fig:methods}
\end{figure*}

As we mentioned in \S\ref{sec:related}, qualitative researchers have charged HCI system builders with misconstruing actual inductive, qualitative research workflows~\cite{friese2026beyondbinary, friese2026coding, rigby2026reflexivethematicanalysishci}. Thus, it was important to review what those workflows are, exactly, to ensure our system is on a firm footing to serve as a baseline even without AI features. We reviewed three methodologies: Charmaz's \textit{Constructing Grounded Theory}~\cite{charmaz2006constructing}; Kawakita's KJ method~\cite{kawakita1973kj}, the historical basis of affinity diagramming, widely used in UX research; and Braun \& Clarke's reflexive thematic analysis~\cite{braun2021thematic}, which is perhaps the most cited inductive method in HCI~\cite{rigby2026reflexivethematicanalysishci}. %
Figure~\ref{fig:methods} provides an overview comparing the workflows of these methodologies. We derived system requirements from this analysis for our system to address. %

\subsection{Charmaz's constructivist grounded theory}

Charmaz's qualitative analysis workflow is depicted at the top of Fig.~\ref{fig:methods}, directly adapting the process diagram and terminology from her book~\cite[p. 11]{charmaz2006constructing}, \textit{Constructing Grounded Theory}, which is widely taught at universities as the modern version of grounded theory.\footnote{There are other variants of grounded theory, but it is out of scope to review these here; interested readers should consult Charmaz~\cite{charmaz2006constructing}.}

Grounded theory analysis begins from \textbf{initial coding} in document reader views like Word, whereby researchers assign qualitative codes at different levels of granularity, typically ``line-by-line.'' (Notably, in grounded theory, the researcher is \textit{not} assumed to start with the entire dataset already collected---thus, initial coding proceeds with a subset of the final dataset.) Adopting Glaser, Charmaz advocates coding with \textit{gerunds} rather than nouns to ensure codes remain focused on actions and processes rather than topics. She offers these guidelines for ensuring quality codes: ``Make your codes fit the data you have rather than forcing the data to fit them... [R]emain open to what the material suggests and stay close to it. Keep your codes short, simple, active and analytic''~\cite[p. 49-50]{charmaz2006constructing}.

Throughout this process, the researcher writes \textbf{memos}: reflexive notes about the codes, tentative ideas, even the research process itself. They use these memos to develop insights about how to cluster codes to form \textbf{categories} (analogous to ``themes'' in Braun \& Clarke~\cite{braun2021thematic}). A memo begins with a title, then describes in greater detail what the researcher means by it: ``Begin your memo by titling it... %
Define the category you intend to treat... %
Forming the definition from your codes and data forces you to pierce the surface. Although you may establish a preliminary, working definition to get a handle on the phenomena, grappling with your material moves the definition beyond description into analysis%
''~\cite[p. 82-3]{charmaz2006constructing}.

These categories or ``focused codes'' are then iteratively compared with the data during \textbf{focused coding} to ``\textit{refine}'' the ``\textit{adequacy}'' of their names and descriptions~\cite[p. 57]{charmaz2006constructing}. Constantly going back to the data is a central tenet of grounded theory, called \textbf{the constant comparative method}. Comparison ensures that categories and codes are well-founded in the source text, thereby ``grounding'' inductive theory in concrete data: ``You ... go back and forth between data collection and analysis and as your theory develops... %
as a combination of inductive and... %
deductive work. You're inductively developing theory and then... %
trying out your hunches here continuously... We can call it an abductive method''%
~\cite[p. 104]{charmaz2006constructing}. The analyst may compare categories, develop higher-order categories (``\textit{concepts}''), and identify relations between categories (``\textit{theoretical codes}'') by writing higher-level memos, or engaging in ``sorting, diagramming, and integrating'' at later stages of analysis, which Charmaz recommends be performed \textbf{by spatially organizing categories ``with cards'' in physical space}.\footnote{Charmaz uses the term ``theoretical sorting,'' but describes the physical process as affinity diagramming: ``Sort your memos by hand in an area where you can see and shuffle them. Turn the computer off for now. A large table works well; the floor can too if you have no cats or children to disrupt your sorted designs. I once plastered my dining room walls with cards containing the titles of my memos. Be willing to experiment with different arrangements of your memos. Treat these arrangements as tentative and play with them. Lay out your memos in several different ways. Draw a few diagrams to connect them.
When you create a sorting that looks promising, jot it down and diagram it''~\cite[p. 117]{charmaz2006constructing}.} Charmaz uses the term \textit{axial coding} to mean identifying higher-order categories-of-categories, and \textit{theoretical codes} to name theorized relations (arrows) between categories. 

Once the researcher has coded the initial dataset, written reflexive memos, and identified and refined tentative categories, they may go out to collect \textit{new} data guided by their emergent insights, a method called \textbf{theoretical sampling}: ``Follow hunches about where to find data that will illuminate these categories and then go \textit{collect} these data... %
Theoretical sampling ensures that you construct full and robust categories and leads you to clarify relationships between categories''~\cite[p. 103]{charmaz2006constructing}. %

Finally, once the analytic categories have ``sufficient''  evidence to substantiate them and no new insights are being uncovered with new data (categories have ``saturated''), the researcher proceeds to writing up the work for publication: ``Categories are `saturated' when gathering fresh data no longer sparks new theoretical insights, nor reveals new properties of your core theoretical categories''~\cite[p. 113]{charmaz2006constructing}. Charmaz calls this \textbf{theoretical sufficiency} (preferring it to saturation, though the principle is similar).

\subsection{Kawakita's KJ method (affinity diagramming)}

Kawakita originally developed (what is today known as) affinity diagramming, widely used in design and UX research, to help analyze qualitative data during his ethnographic research in Nepal in the 1950s. This method was originally dubbed the ``KJ method'' after Kawakita's initials, and adopted in Japanese business. Kawakita clarified and improved it over many decades. There are four steps:

\begin{enumerate}
    \item \textbf{Label making}: ``to record one concept on a label usually in the form of [a] sentence''%
    ~\cite{kawakita1973kj}. In contemporary terms, Kawakita was turning field notes into qualitative codes.
    \item \textbf{Label grouping}: ``randomizing the concepts or thoughts by shuffling the cards or labels and then grouping the labels into `teams' [clusters]... intuitions will guide this process''~\cite[p. 236]{scupin1997kj}. This step also requires ``repetition of the steps of making teams [clusters] of labels and title making. Through this process, a number of labels are organized, not by the classification based on some pre-conceived ideas but according to the appeals of original labels''~\cite{kawakita1973kj}. This inductive clustering may be nested, with KJ calling researchers to collapse clusters into a single label to more easily cluster at higher levels of abstraction: ``Next, each bundled set is treated \textit{as if it were a single source label (its title only)}... %
    and a \textit{second-level group} formation begins''~\cite{kawakita1973kj}. 
    \item \textbf{Chart making}: ``organized labels are spread spatially on a sheet according to the recognition of natural relationship[s] among the titles or labels''~\cite{kawakita1973kj}. The chart ``will have arrows to indicate cause and effect relations, or order of occurrence, interdependence, connection, or contradictions''~\cite[p. 236]{scupin1997kj}.
    \item \textbf{Explanation}: Writing an ``explanatory story [from the chart] making connect[ions between] all labels''~\cite{kawakita1973kj}. 
\end{enumerate}

These mirror Charmaz's steps of initial coding (codes), focused coding (categories), axial coding and theoretical coding (higher-order ``concepts'' and relations), and writing an account (Fig.~\ref{fig:methods}). %

Two terms Kawakita uses are also worthy of mention. During affinity diagramming, some cards will ``not seem to belong with other'' affinity clusters: \textbf{lone wolves}~\cite[p. 236]{scupin1997kj}. Cluster labels are also called \textbf{\begin{CJK}{UTF8}{min}志\end{CJK} (kokorozashi)}, some translations for which are ``ambition'' or ``aspiration''---a cluster's given name is the ``aspiration'' of its clustered evidence. For Kawakita, the process of inductive labeling is fundamentally reflexive, producing not just data but \textit{a changed self}: ``[F]irst, there is chaos, and then a sort of impulse that something must be done appears... Once they take [the cards] and label them, data is born... [O]nly after
data is created in this way, \textit{the ‘I’ or the self is born to encounter that data}... [T]his is where the separation of the subject occurs for the first time''%
~\cite[p. 6]{iba2017kj}. %

\subsection{Braun \& Clarke's reflexive thematic analysis}

Braun \& Clarke's (B-C) reflexive thematic analysis (RTA) %
is characterized by six ``phases,'' shown in Figure~\ref{fig:methods}: (1) a \textbf{familiarisation} stage of reviewing the data; followed only then by (2)~\textbf{coding}; then (3)~clustering codes into draft \textbf{themes}, whose contents are then (4) \textbf{scrutinized}, reviewed and updated; before themes are finally (5) refined, by providing specific \textbf{names and descriptions} for each; these provide the foundation for (6)~the \textbf{report}, writing up the findings~\cite[p. 80]{braun2021thematic}. 

The first step of familiarisation, or \textbf{immersion in the data}, ``involves reading and re-reading through text-based data items'' until %
the analyst ``get[s] to the point where, if suddenly your data got stolen... you’d be able to describe [it] fairly well''~\cite[p. 42-3]{braun2021thematic}. At the end of this phase,  B-C advocate the researcher make ``systematic \textit{overall} \textbf{formalisation notes} related to the \textit{whole} dataset'' directly prior to coding~\cite[p. 47]{braun2021thematic}. These initial notes, part of a broader practice of \textbf{reflexive journaling}, resemble diary entries where the researcher reflects on their process, positioning, and hunches about empirical phenomena. %

Phases 2-5 resemble grounded theory's phases of initial coding and focused coding. Initial codes are line-by-line: ``reading each data item closely, and tagging all segments of the text where you notice any meaning that is potentially relevant to your research question with an appropriate code label''~\cite[p. 53]{braun2021thematic}. Codes are inductive and evolve as coding proceeds~%
\cite[p. 54]{braun2021thematic}.\footnote{B-C also characterize two types of codes. Semantic codes ``capture explicitly-expressed
meaning... [and] stay close to the language
of participants,'' while latent codes ``focus on a deeper, more implicit or conceptual level of meaning, sometimes quite abstracted from the obvious content''~\cite[p. 57-8]{braun2021thematic}.} 
Researchers cluster codes into named \textbf{themes}. To perform clustering, B-C encourage \textbf{putting codes on physical notes and spatially organizing them}, what they call making \textit{thematic maps}. A theme can start as a \textbf{provisional} label, with its \textbf{boundaries} later explicitly defined and articulated as analysis proceeds. Like grounded theory's \textit{memo-writing}, researchers are encouraged to make reflexive notes throughout all stages, both related to individual themes as well as more abstract reflections on their analytic process. 

One important difference with grounded theory is that, like Kawakita, B-C \textit{assume the analyst starts with a complete dataset}, and view initial coding as \textit{a systematic, full-dataset pass}. (In grounded theory, initial coding is often started from limited data.) %

Finally, these three methodologies may be sorted into a rough progression: the KJ method forms the basis of coding and organizing codes into higher-order themes; RTA extends this process with formalized reflexive practices; and grounded theory extends RTA to fold data collection into the process, allowing the researcher's emerging insights to guide data collection and sampling.\footnote{B-C describe the difference similarly, positioning thematic analysis as an ``abbreviated use'' of GT: ``TA is more straightforward than GT, the procedures are fewer and less complex, and there is a clearer pathway through them... [In TA] the goal is to identify patterns... [not] develop a grounded theory... Data are collected independent from the analytic development... The sample is relatively small... [and] time is limited''~\cite[p. 43]{braun2021can}.} KJ's goal is to form themes; RTA's is to generate patterns that suggest underlying structure; and grounded theory aims to synthesize a theory that can transfer to new settings. 

\subsection{Derived system requirements from method comparison} \label{sec:design-goals}

From our comparative review, we derive a set of features required for an interpretivist QDA tool to support all three methodologies. For each requirement, we substantiate it with reference to our theory-based analysis above. %

\dc{Spatially clustering data snippets (whether extracts or analytic codes) as cards on a board.} All methods recommend spatially organizing codes in physical space, especially during later stages of analysis. The difference is where diagramming appears: %
uniquely, Charmaz foregrounds document reading views during early stages (i.e., in a word document with highlights and margin comments).

\dc{Flexible moves between spatial organization of analytic data and examining data in its original document.} Charmaz and B-C argue for diagramming practices but also constantly returning to the data (remaining ``close to the data'' and the method of ``constant comparison'') to verify, refine, and re-think codes, themes, and insights. Their practices demand for researchers to constantly go back and forth between document and diagram views---spatially organizing codes and themes by intuition, then flexibly returning to the raw documents, in an iterative fashion.

\dc{Hierarchically cluster data snippets at arbitrary depth.} All methodologies describe \textit{hierarchically} clustering data at later stages (clusters of data form codes that are themselves clustered to form higher-level codes, recursively).\footnote{Albeit using different terms: Charmaz uses the progression \textit{code}, \textit{category}, and \textit{concept}; KJ uses \textit{label}, \textit{group}, and \textit{second-order group}; and B-C use \textit{code} and \textit{theme}. Although KJ clustered qualitative codes, his method is agnostic to the data used.} Charmaz and KJ also suggest to \textit{collapse} clusters into their thematic labels, to manage complexity. %

\dc{Encourage active, critical (re)engagement with the data, and avoid getting too attached.} The system should encourage an active, critical mindset, calling attention to engage critically with the data and its interpretation. All methodologies discuss not getting attached to a particular formalization early on. %

\dc{Theoretical sampling to seek specific new data (``follow hunches'').} The system should allow users to seek out new data or sample unlabeled content from existing datasets. Even given a large dataset, Charmaz recommends grounded theorists start with a \textit{subset} of data to analyze, and then expand. While for some contexts, ``sampling'' is venturing back into the field (e.g., interviewing new people), ``sampling'' could be returning to the full dataset. %

\dc{(In)sufficiency and (un)suitability  detection.} \textit{Sufficiency} refers to whether the evidence in a cluster is ``sufficient'' enough for the label to be considered a major phenomenon, rather than an outlier (i.e., whether the theme is ``saturated'' with evidence, although both Charmaz and Braun \& Clarke dislike the term theoretical saturation~\cite{charmaz2006constructing, braun2021thematic}).
\textit{Suitability} refers to how suitable the label or code is for the cluster. A suitable label accurately and succinctly describes its supporting evidence (the elements of the cluster); an \textit{unsuitable} one is not well-supported, overly vague, or too specific. A suitable code ``suits'' its label, i.e., is not contradictory or irrelevant.

\dc{Memo-writing to describe intent behind categories/themes and delineate boundaries.} Both Charmaz and B-C ask researchers to define their themes at length, not simply name them. The process of theme definition is central to interpretivist theorization.

\dc{Reflexive journaling, familiarisation notes, and advanced memos.} While memo-writing attaches analytic descriptions to snippets of data, reflexive methods also argue for moments of one-off recording for broader reflections, outside of being attached to specific data \textit{per se}. 

\dc{Offer feedback on the quality of labels used for codes and themes.} Both Charmaz and B-C have guidelines on what constitutes good quality codes and themes, arguing that researchers must avoid `topic'-based labeling.

\dc{In-line coding on the document.} Important for completeness, even if well-supported by current tools.

\vspace{2mm}

\noindent{} Finally, there is a final goal to support writing methodology sections, which both \citet{braun2019reflecting} and \citet{rigby2026reflexivethematicanalysishci} raise, but we excluded it here to focus our investigation on the process of analysis.

\section{Formative Prototyping}\label{sec:formative-prototype} An early prototype of \system{}, with no AI features nor reader view, was originally built to help co-authors perform inductive thematic analysis of interview data for a published paper at CHI 2026. 
The system was later extended by one coauthor---originally unknown to the previous authors---for qualitative analysis during a class project. We thus knew that the system was already capable of supporting QDA. 

However, in the process of using the prototype for these real-world QDA tasks, we encountered two frustrations: First, codes-as-notes were detached from the source material, impeding constant comparison~\cite{charmaz2006constructing} and requiring a cumbersome process to extract, import, and return to the data. Second, as notes accumulated, it became tedious to cluster new data, double-check cluster quality, and search for relevant notes. 
These were the grounded, real situations that naturally led us to consider that AI could be helpful, were it thoughtfully integrated. Only then did we encounter the debates on AI for QDA~\cite{werejectuseaiqual, friese2026beyondbinary}, and considered that \system{} would be a great opportunity to study degrees of AI assistance. Responding to the aforementioned complaints (\S\ref{sec:theory}), we then reviewed inductive QDA methodologies and our prototype's ability to support them, extending its features such that it could technically be used for any of them.

\section{System Design} \label{sec:design} \label{sec:features}

\begin{figure*}
    \centering
    \includegraphics[width=\linewidth]{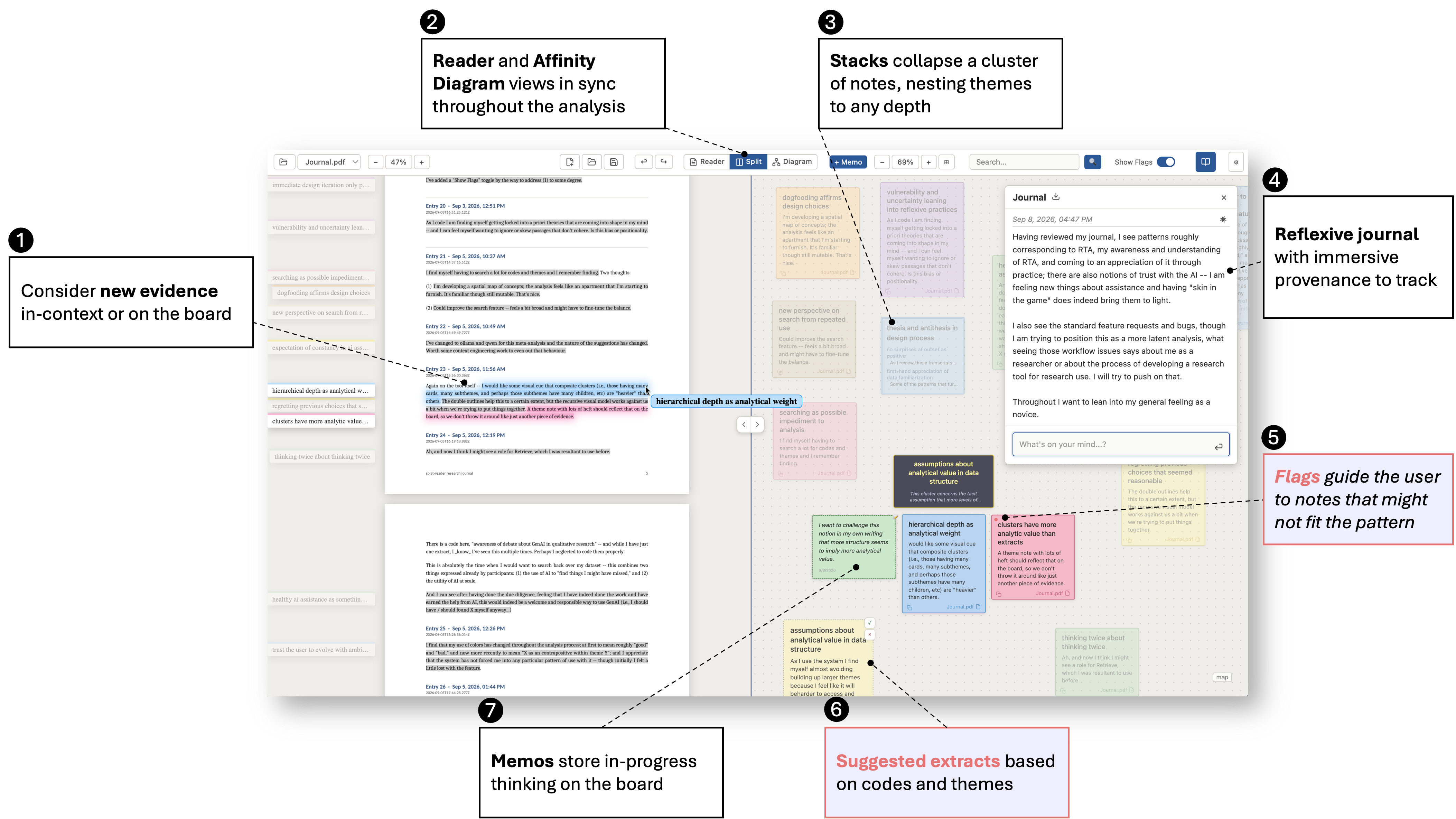}
    \caption{\system{} is a dual-view interface with a PDF reader view (``Reader'') and an affinity diagramming view (``Diagram''). The Reader (left) has basic features for text document review, including scroll and zoom, and a drop-down menu to switch between documents. Annotated \textit{data extracts} appear as \textit{highlights} in the Reader, and \textit{notes} in the Diagram; both display the code and verbatim extract. 
    The user manipulates notes to make labeled \textit{clusters} by clicking and dragging in the Diagram canvas (right). Here the user hovers on a highlight, which foregrounds its cluster (``assumptions about analytical value in data structure'') in the Reader and Diagram.}
    \label{fig:system-ui}
    \Description{Annotated screenshot of the Spot interface in split view: a PDF reader showing journal entries with colored highlights on the left, and a dotted canvas of colored notes on the right. Seven numbered callouts point to the main features.}
\end{figure*}

\system{} was designed to support the system requirements from \S~\ref{sec:design-goals}. 
Figure~\ref{fig:system-ui} shows an overview of the interface. It is a dual-view interface with a PDF reader view (hereafter, ``Reader''), where the user collects and annotates data; and an affinity diagramming view (``Diagram''), where they arrange these data into hierarchical labeled groups. 
\footnote{All the figures in this section use material from a qualitative analysis of the \textit{reflexive journal} that the author kept during his qualitative analysis of \textit{trial transcripts and survey data}, which were both performed in \system{}; see Sections~\ref{sec:qual-findings} and~\ref{sec:meta-findings}, respectively.}

\begin{figure*}
    \centering
    \includegraphics[width=\linewidth]{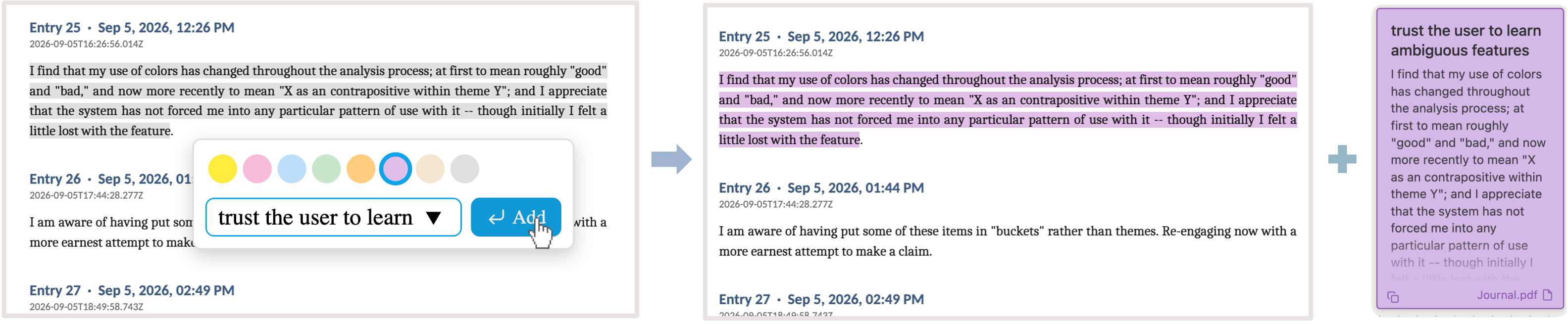}
    \caption{\textit{Data extracts} as \textit{highlights} and \textit{notes}. To create an extract, the user selects a range of text in the Reader, and assigns a color and associated code (left). This creates a colored \textit{highlight} in the Reader (center), and a corresponding \textit{note} in the Diagram (right).}
    \label{fig:how-notes-are-made}
    \Description{Three-step sequence. A sentence in a journal entry is selected and a popup offers color swatches and a code field reading "trust the user to learn." Next, the sentence appears highlighted in purple in the document. Finally, a matching purple note appears with the code as its title, the quoted sentence, and a Journal.pdf source tag.}
\end{figure*}

\begin{figure*}
    \centering
    \includegraphics[width=\linewidth]{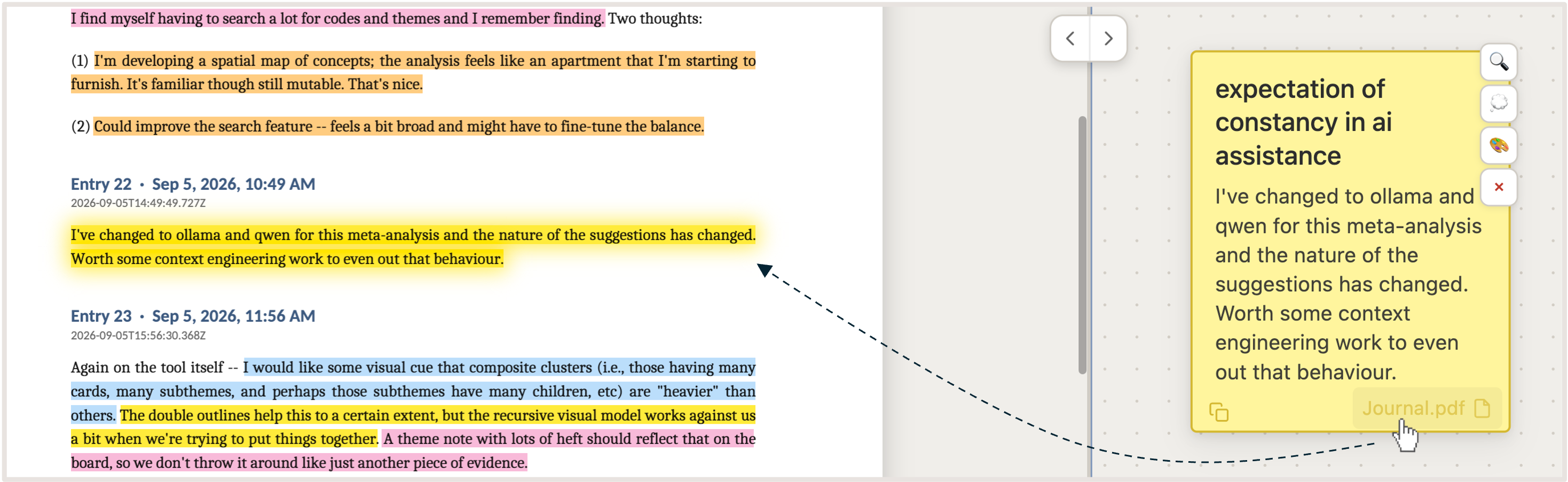}
    \caption{Go-to-source feature. Clicking at the bottom of a note brings up the corresponding document and highlight in the Reader, permitting the user to review the quote in its original context.}
    \label{fig:go-to-source}
    \Description{Split screenshot. On the right, the cursor clicks the Journal.pdf tag on a yellow note titled "expectation of constancy in ai assistance." A dashed arrow leads to the left, where the Reader has scrolled to the same passage, highlighted in yellow in its original journal entry.}
\end{figure*}

\paragraph{Data Extracts} The primary unit of meaning in \system{} is the \textbf{data extract}, which exists simultaneously as an annotated \textbf{highlight} in the Reader, and a \textbf{note} in the Diagram. To make an extract, the user selects a range of text in the Reader and assigns it a \textbf{code} and a \textbf{color} (Figure~\ref{fig:how-notes-are-made}). Edits on one surface are reflected in the other:~changing a note's code or color updates its corresponding highlight, and vice versa. A note's quote text is not editable; for free-text thoughts we provide \textbf{memos} (see below).

\paragraph{Reader-to-Affinity Diagram Coupling} The interface encourages jumping between the Reader and Diagram, to support the iterative and dialogic nature of coding and analysis:
~hovering on a \textit{highlight} foregrounds its \textit{cluster} in the Diagram (as in Figure~\ref{fig:system-ui}); clicking on a \textit{note} surfaces its corresponding \textit{highlight} in the Reader (Figure~\ref{fig:go-to-source}).

\begin{figure*}
    \centering
    \includegraphics[width=\linewidth]{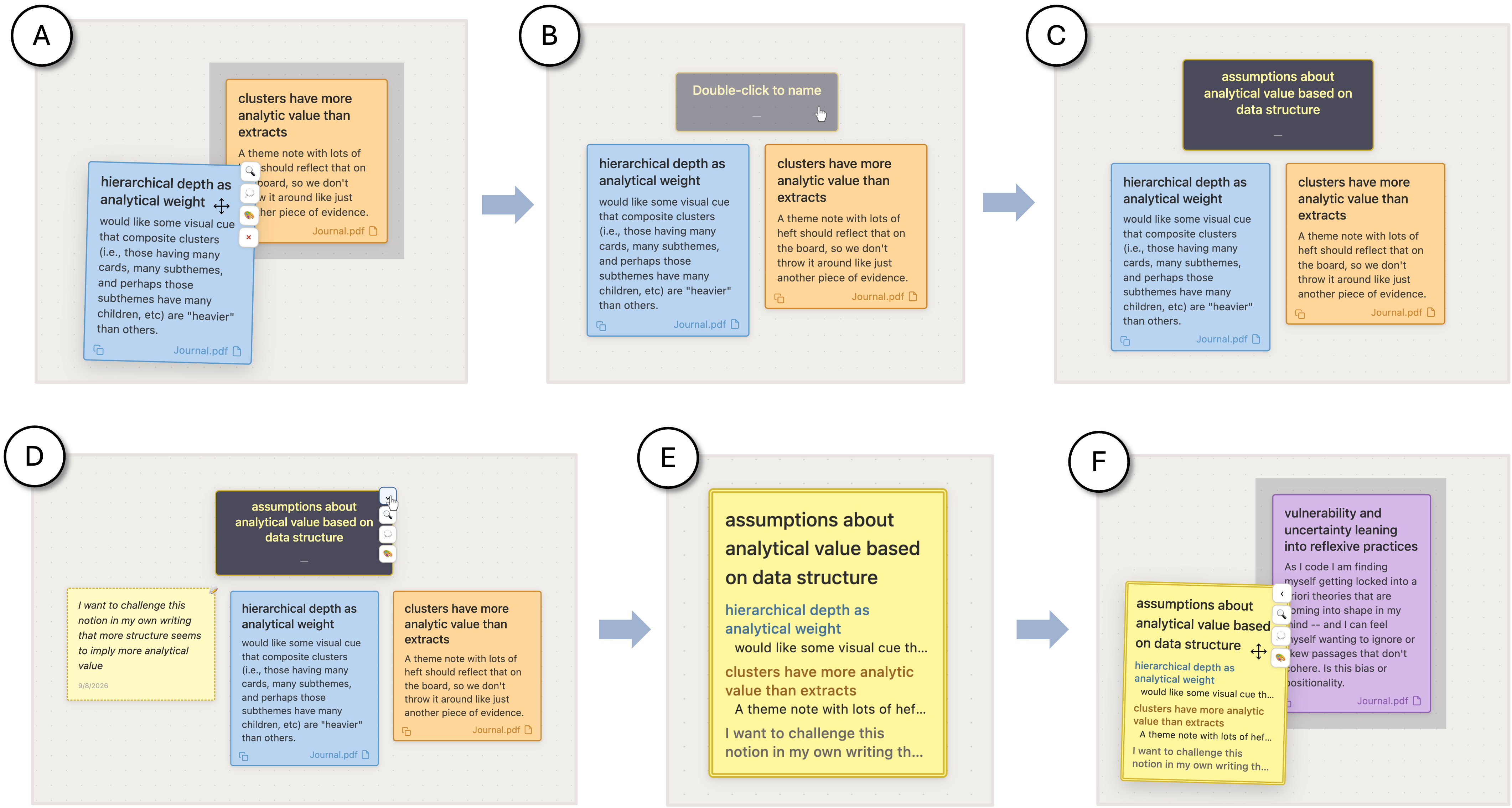}
    \caption{Inductive workflow.~A \textit{cluster} is a collection of notes with an associated title card representing one level of inductive abstraction. Dragging and dropping a note close to another note (A) creates a new cluster with a blank title card (B). This card contains a title and optional comment field that can be edited by double clicking (C). Clusters can grow to any size as new notes are dragged in (D). Clusters can be collapsed into \textit{stacks} (E), which can in turn be used to form new clusters (F).}
    \label{fig:notes-and-clusters}
    \Description{Six panels, A to F. Two notes are dragged together to form a cluster with a blank title card, which is then named. A memo joins the cluster, the cluster collapses into a single stack card listing its contents, and the stack is dragged onto another note to begin a higher-level cluster.}
\end{figure*}

\paragraph{Clusters} A \textbf{cluster} is a collection of notes with an associated title card, and represents one level of inductive abstraction. The term is 
a nod to Clarke and Braun, who describe \textit{clustering codes} in RTA---it is otherwise comparable to \textit{groups} in the KJ method or \textit{focused codes} in Grounded theory (Figure~\ref{fig:methods}). To make a \textit{cluster}, the user drags one note onto another (Figure~\ref{fig:notes-and-clusters}). Title cards have a \textbf{title} field and an optional \textbf{comment} field to capture cluster-specific reflections.

\paragraph{Stacks} Users may \textbf{collapse} a \textit{cluster} by clicking on its title card, turning it into a \textbf{stack}. A \textit{stack} resembles a standard note but displays a nested list of its contents, their codes and source texts (Figure~\ref{fig:notes-and-clusters}, E).

\paragraph{Infinite Nesting} Our data model uses a linked tree structure to support infinite nesting; so \textit{stacks} behave like \textit{notes}.
Users can cluster stacks with \textit{each other} to establish a second order of induction---corresponding to \textit{second-level grouping} in the KJ method, or roughly \textit{themes} in RTA, or \textit{categories} in Grounded theory. 
These higher-order clusters can become stacks themselves which in turn can form clusters, corresponding to \textit{higher-level groups} (KJ method), themes with subthemes (RTA), or categories with subcategories (Grounded).

\paragraph{Memos} \textbf{Memos} are free-text items that are not connected to any document. Each sports a time stamp reflecting its date of creation. 
They serve a complementary reflexive function to the \textit{journal}.

\paragraph{Reflexive Journal} The \textbf{journal} is a floating panel for capturing free-text reflections during analysis (Figure~\ref{fig:system-ui}, upper right). 
The panel displays past entries in a running history with their date and time. 

\paragraph{Immersive Provenance} To track the evolution of codes and themes, we provide a provenance feature that lets researchers revisit key moments in the past. Clicking on a previous journal entry brings the system to that state, showing the Diagram and Reader as they were when that entry was made. 

\subsection{Subordinate AI Features}
\label{sec:AIfeatures}
Prior researchers posit that AI features, if implemented respectfully and with deference to the researcher, can positively support reflexive QDA~\cite{greenhalgh2026, friese2026coding}. We therefore propose the following suite of ``Subordinate'' AI features. In so doing, 
we aim to increase cognitive engagement~\cite{gajos2022people} with the analysis and material, and for users to interact thoughtfully and intentionally with the AI suggestions, rather than follow them passively or heuristically~\cite{buccinca2021trust}.

\begin{figure}
    \centering
    \includegraphics[width=0.92\linewidth]{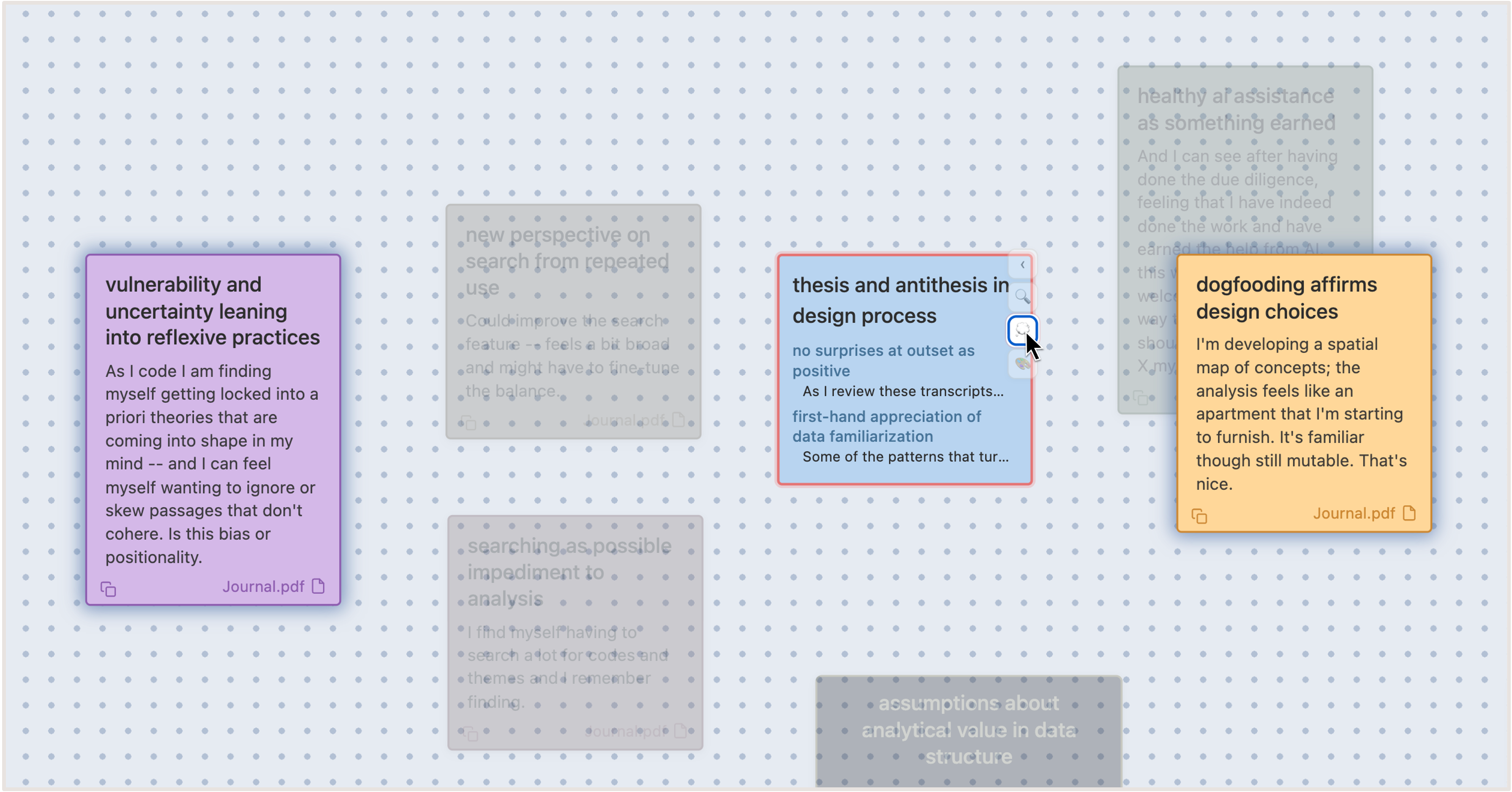}
    \caption{Focus mode pulls semantically relevant notes to the foreground for easy comparison to a target note or cluster.}
    \label{fig:focus-mode}
    \Description{Canvas in Focus mode. A blue stack titled "thesis and antithesis in design process" is outlined in red, with the cursor on its Focus button. Two related notes are pulled beside it at full opacity, while unrelated notes and a cluster title card are faded gray in the background.}
\end{figure}

\paragraph{Focus}%
As the canvas grows, it can be easy to lose track of distant extracts that might be relevant to a cluster or theme under development. To address this issue, we provide a \textbf{Focus} mode:~by clicking \textit{Focus} on a target note or cluster, the system temporarily pulls in semantically-related notes and clusters, and pushes semantically-distant items to the back (Figure~\ref{fig:focus-mode}). From within this view, the user can pull in notes to the focused cluster, or reposition items to stay nearby (by dragging floating items into the focused cluster or into a new position on the board). Clicking the \textit{Focus} button again returns all unmanipulated items to their original positions.

\begin{figure*}
    \centering
    \includegraphics[width=\linewidth]{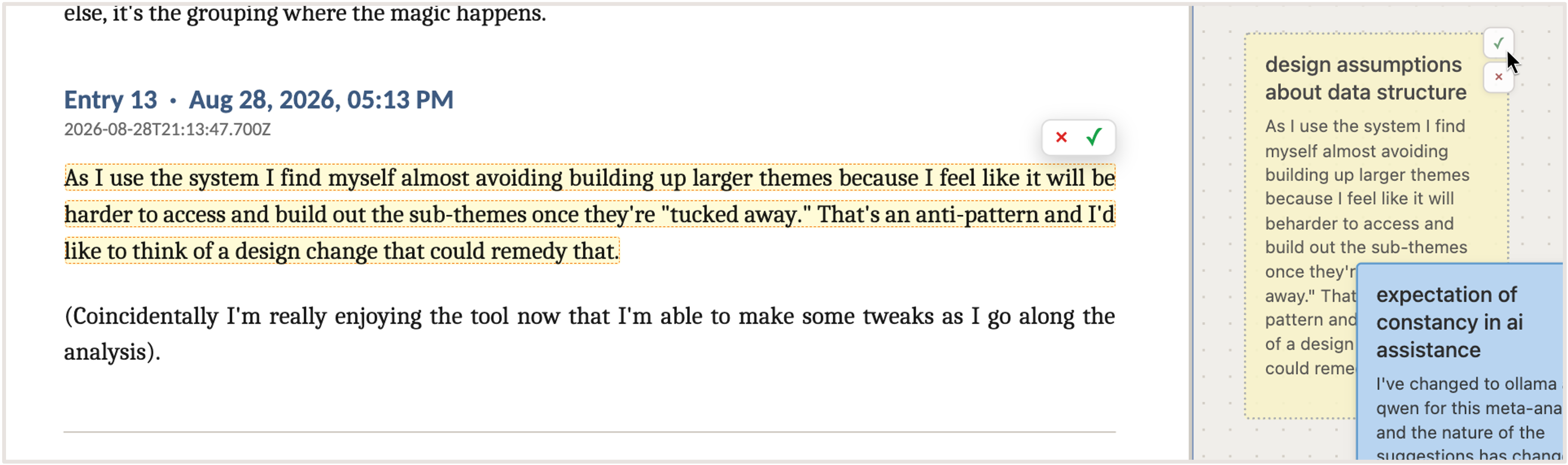}
    \caption{Suggestions. \system{} can retrieve suggested extracts from the live document to match the pattern of a given cluster, informed by the analysis on the board as well as the user's reflexive journal. Suggestions appear as dotted highlights in the Reader, permitting review in context of the source material, and as dotted notes in the Diagram, permitting review in context of the developing analysis.}
    \label{fig:suggestions-ui}
    \Description{Split screenshot of an AI-suggested extract. In the Reader, a journal passage has a dotted yellow outline with reject and accept buttons. On the canvas, a matching semi-transparent note with a dotted border has its own accept and reject buttons, with the cursor on accept.}

\end{figure*}

\paragraph{Retrieve} There are many scenarios in which it is desirable to return to the text for related evidence.
To support this process, we provide an analysis-driven \textbf{Retrieve} feature. Clicking the \textit{Retrieve} button on any note or cluster will find suggested extracts (\textbf{suggestions}) from the currently-open document that may be pertinent. 
The engine considers all text from the note or cluster---including \textit{codes}, \textit{memos}, \textit{comments} and source text---as well as reflexive notes from the \textit{journal}. Suggestions appear to the user one-by-one, both (1)~as semi-transparent notes, 
and (2)~as corresponding highlight suggestions 
(Figure~\ref{fig:suggestions-ui}). Suggestions 
can be accepted or rejected (``reviewed'') in the Diagram or Reader view. 

\paragraph{Flags} It is expected in the analysis processes described in \S~\ref{sec:theory} that codes and excerpts will shift in meaning and significance over time. 
As the analysis scales, it can be difficult to know where to look to make sure that no extract is out of place, misinterpreted, or under-leveraged. To address this issue, we provide \textit{Flagged Notes}. 
During analysis, the system actively reviews each note and cluster, its source content as well as its code and its hierarchical chain of belongingness (i.e., any higher level codes), taking into account any memos, title-card comments, the respective colors of the notes, and all entries in the journal. Each note is rated for suitability given its context; those with a low rating are flagged with a small red dot. Hovering over this dot reveals a comment from the system explaining why the note was flagged. All suggestions can be dismissed by clicking. If the user chooses to act on a suggestion by, for example, re-coding or moving the note, this note is re-evaluated, at which point the system's comment may change and the dot may even disappear. Following~\cite{gajos2022people}, we explicitly refrain from making comments that are phrased as explicit action suggestions. 
As an example, in the qualitative analysis that we performed on our transcript data for the study that follows, we developed one note whose code is ``\textit{AI suggestions too literal},'' belonging to a cluster called ``\textit{expressing that AI is good for summaries but not good for interpretation}.'' It was flagged with the following comment: \textit{``This item's title and content concern the literalness of AI suggestions rather than the summary-versus-interpretation distinction central to this group.''} reflecting a prior observation made by the analyst in the reflexive journal.

\section{User Study}

We evaluated \system{} through an ablation study with three conditions representing increasing \textit{degrees} of \textit{AI initiative}:~a \textit{baseline} with no AI assistance; \textit{Subordinate AI}, our proposed system (\S~\ref{sec:design}) which retrieves relevant evidence and flags potential inconsistencies in researcher-led analyses; and \textit{Proactive AI}, described in \S~\ref{sec:proactive-features} below, which can additionally generate codes and group them into themes autonomously. 

Having argued for interpretivist research, evaluating our system through a controlled study feels like something of a methodological incongruence---perhaps another instance of HCI's tendency to approach qualitative research through positivist values~\cite{rigby2026reflexivethematicanalysishci}. Yet, comparing subordinate and proactive AI on the same datasets lets us examine concretely to what extent each degree of AI integration supports researchers' own meaning-making, versus replacing it~\cite{gupta2026genAIinqualresearch}.

In addition to the ablation study, the first author deliberately employed RTA to analyze our qualitative study data using \system{}  \textit{with all three subordinate AI features active}, journaling and writing memos throughout the process. In \S\ref{sec:meta-findings}, we offer reflections on \system{}'s design from this autobiographical usage~\cite{sengers2012autobiographical}. %

\subsection{Research Questions}

We ask whether generative AI can help qualitative analysis without compromising interpretive integrity. Our analysis is guided by the following research questions:
\begin{enumerate}[label=\textbf{RQ\arabic*:}, leftmargin=*]
    \item How do researchers describe the difference between assisted and unassisted analysis, and between degrees of AI initiative? 
    \item How does the degree of AI initiative affect the researcher's sense of ownership, control, and agency over the analysis process, and understanding about the resulting analysis?
    \item How does assistance, its presence and degree, affect the amount of analytical labor?
    \item How does assistance affect the nature of the analysis? Does it surface patterns that the analyst reports they would not otherwise have noticed, or lower the diversity of analyses between users?
\end{enumerate}

\subsection{Methods}
We use a partial within-subjects design. All participants perform a qualitative analysis task twice, in two of three possible system ablations (below). Each task is performed on one of two small, publicly available datasets (\S\ref{sec:datasets}). For each participant, the condition, order, and dataset are pre-assigned via a balanced block design. This study was approved by the Comité d’éthique de la recherche en sciences et en santé (CERSES) at Université de Montréal (protocol number: 2026-8740).

\subsubsection{Conditions}
The three conditions are:
\begin{enumerate}
    \item the \textbf{baseline} engine with no AI features (see \S\ref{sec:features}, excluding the subordinate AI features of \S\ref{sec:AIfeatures}); \label{item:baseline}
    \item the system with the \textbf{subordinate AI features} (\S\ref{sec:AIfeatures}) \label{item:subordinate}
    \item our system running an additional suite of \textbf{proactive AI} features \label{item:proactive}
\end{enumerate}

By pairing (\ref{item:baseline}) and (\ref{item:subordinate}) we measure the effect of our subordinate AI. By comparing (\ref{item:subordinate}) and (\ref{item:proactive}) we can assess the effect of the level of AI \textit{initiative} in qualitative coding. Comparing (\ref{item:baseline}) to (\ref{item:proactive}) gives a sense of whether proactive AI assistance is preferable to none at all.

\subsubsection{Proactive AI Features} \label{sec:proactive-features}

In order to best represent a proactive AI workflow, all prompts are minimally adapted from a published, recent open-source system designed to support a semi-automated workflow in RTA~\cite{sharma2025details}. While other examples of automated RTA have been called out explicitly by qualitative researchers objecting to GenAI (e.g.,~\cite{de2024performing}), we elected to adapt a system that we considered to be thoughtfully designed (albeit given a differing design philosophy from our own) and using modern best-practices for LLM-supported systems.

We include the following features in the proactive condition, demarcated as three clearly labeled buttons on the application toolbar:
\begin{enumerate}
    \item \textbf{Generate Codes}:~Populate the Reader and Diagram view with suggestions as highlights and notes, including proposed codes.\label{item:generatecodes}
    \item \textbf{Group Codes}:~Consolidate similar codes into groups (the approximate equivalent of focused codes or sub-themes), providing a brief description in the comment field. \label{item:groupcodes}
    \item \textbf{Group Themes}:~Collapse clusters into stacked notes and consolidate these into named themes, including a written description in the comment field. \label{item:groupthemes}
\end{enumerate}

We made an earnest attempt to reproduce these features in good faith, testing and developing them in preliminary pilot studies alongside the proposed system. In order to reproduce a plausible proactive assistant workflow, all proactive features are aware of the current state of the analysis, including notes, memo notes and clusters on the board, as well as any journal entries. Proactive functions are designed to be additive and non-destructive---in addition to generating new codes, (\ref{item:generatecodes}) will attempt to contribute to any live clusters on the board; (\ref{item:groupcodes}) will not split apart existing groups; and (\ref{item:groupthemes}) will reason with the clusters on the board, including any adjustments made by the researcher.

\subsubsection{Datasets} \label{sec:datasets}
For material we use two publicly available datasets used by Clarke \& Braun for teaching reflexive thematic analysis~\cite{braun2021thematic}: 1) the \textbf{Men and healthy eating dataset}~\cite{braun2022menhealthyeating}, four short online articles discussing healthy eating for men (total 3011 words); and 2) the \textbf{Childfree dataset}~\cite{braun2022childfree}, an anonymized Facebook discussion thread, following from a news clip discussing the choice to not have children. %
The original \textit{Childfree} dataset is 7374 words, but we truncated it to 3166 words by lopping off later pages so that both datasets were approximately the same length. %
We selected these datasets because, as teaching materials, we expect neither to present a substantial impediment to analysis; they are also both short enough to read in their entirety within a time-limited experiment. At an average reading rate of 238 WPM~\cite{BRYSBAERT2019104047}, our prepared datasets each take about 13~minutes to read.

\subsubsection{Participants}

We recruited researchers from our academic network, selecting for those who had published at least one empirical paper involving inductive qualitative analysis. We screened prospective participants at the start of each session by discussing their research experience; those unfamiliar with core procedures, such as coding, did not proceed. One participant left before the second task for unrelated reasons and was excluded, leaving 18 participants. Participants received \$40. 

\begin{figure*}[t]
\centering
\begin{minipage}[c]{0.48\linewidth}
  \centering
  \includegraphics[width=0.95\linewidth]{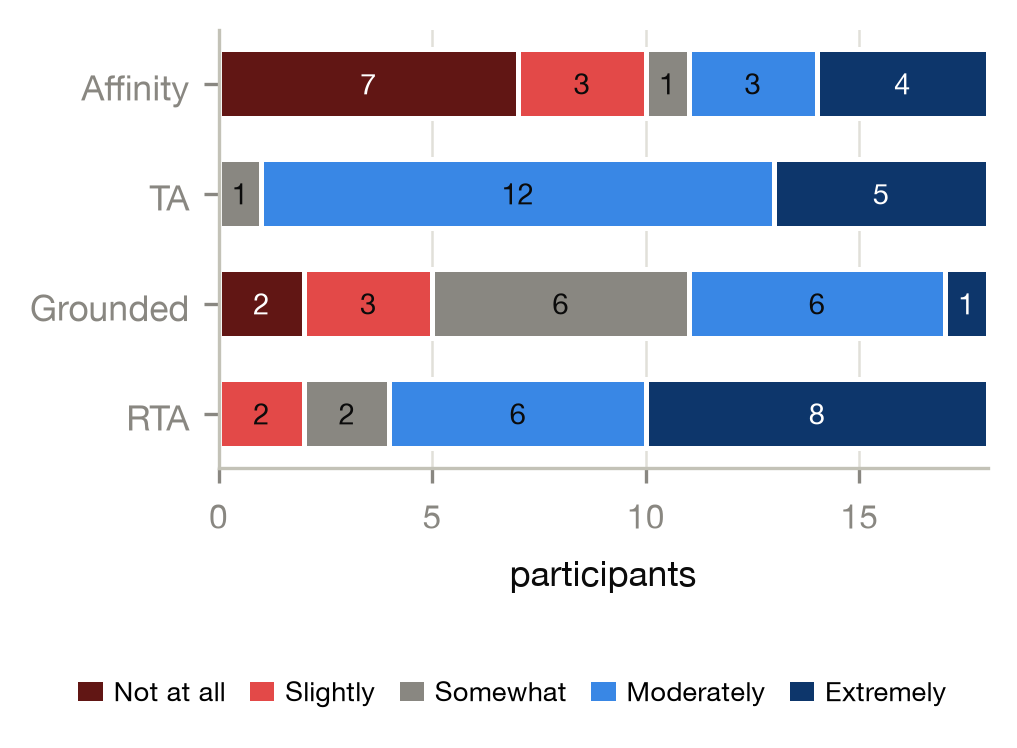}
  \captionof{figure}{Familiarity with qualitative analysis methods: participants were most familiar with thematic analysis (TA) and reflexive thematic analysis (RTA).}
  \Description{Stacked bar chart of participants' self-rated familiarity with affinity diagramming, thematic analysis, grounded theory, and reflexive thematic analysis, from ``not at all'' to ``extremely.''}
  \label{fig:intake-method-familiarity}
  \Description{Horizontal stacked bar chart of 18 participants' familiarity with four methods. Most were moderately or extremely familiar with thematic analysis and reflexive thematic analysis, familiarity with grounded theory was mixed, and 10 of 18 were not at all or only slightly familiar with affinity diagramming.}
\end{minipage}\hfill
\begin{minipage}[c]{0.48\linewidth}
  \centering
  \captionof{table}{Participant demographics.}
  \label{tab:sample}
  \begin{tabular}{@{}lrr@{}}
  \toprule
  measure & mean (SD) & median [range] \\
  \midrule
  Age (years) & 32.4 (5.9) & 31 [25--46] \\
  \quad female (n = 13) & 32.5 (6.8) & 30 [25--46] \\
  \quad male (n = 5) & 32.2 (2.9) & 32 [29--36] \\
  Research experience (years) & 4.5 (3.3) & 3 [2--15] \\
  Self-rated expertise (1--5) & 3.3 (0.6) & 3 [2--4] \\
  Need for Cognition (1--5) & 4.1 (0.5) & 4.17 [3--5] \\
  \bottomrule
  \end{tabular}
\end{minipage}
\end{figure*}

Table~\ref{tab:sample} summarizes participant demographics. Seventeen participants hold advanced degrees (10 master's, 7 doctorates), and one holds a bachelor's degree. Thirteen are graduate researchers, two are postdocs, and the remainder identified as university faculty, industry professional, and ``Other.'' Participants reported a median of 3 years of qualitative research experience (range: 2--15); ten self-rated as having \textit{Moderate} experience, seven as having \textit{Extensive} experience, and one as having \textit{Basic} experience. Twelve work in HCI, UX, or design; other fields include education/psychology (2), health (2), information studies (1), and music theory (1).

Participants reported being most familiar with RTA and thematic analysis (both med=4 on a 5-point scale), followed by grounded theory (med=3) and affinity diagramming (med=2; Figure~\ref{fig:intake-method-familiarity}). Familiar tools listed include NVivo and Miro (8 each), ATLAS.ti (6), Taguette and QualCoder (4 each), Excel (2), and Figma, Premiere Pro, and tldraw (1 each). Participants also reported high need for cognition on the NCS-6~\cite{lins2020very} (median=4.17, range: 3--5).

\subsubsection{Procedure}

After informed consent, participants completed an onboarding survey covering demographics (age, education, occupation), qualitative research experience, and familiarity with QDA software and methodologies.

Participants then read four slides of general instructions and watched an instructional video covering basic system operation. The instructions asked them to move through (in a potentially non-linear fashion) five steps of RTA proposed by Clarke and Braun.\footnote{We exclude the final step, write-up.} In the instructions, we acknowledge that RTA typically takes days or weeks, and that the exercise is designed to impel them to experience the full workflow of the tool, and that there is no single right answer. At the same time, we ask that participants establish themes that they ``can defend,'' which we described as: grounded in the data, and meaningful to them. We asked them to use the reflexivity tools (journal and memo notes), and think out loud. We instruct participants to aim for approximately twenty data extracts; we do not specify a target number of themes.

Each AI condition also has a short additional video introducing its features. For those who begin with a condition with fewer features, we play remaining excerpts introducing any new relevant features before the second trial. If a participant moved to an ablated condition (e.g., proactive to baseline), we simply told them which features were missing.

\paragraph{Training} Before each trial, participants were able to practice untimed with a toy dataset. The experimenter guided them through highlighting, editing and clustering notes, and condition-specific features.

\paragraph{Qualitative Analysis Task} In each task, participants were allowed up to 40~minutes to read and analyze one dataset. We presented this as a firm limit to keep the session on schedule, allowing participants to end early once they finished with their analysis. At 20~minutes, we notified them of the time and, if necessary, encouraged them to engage with any yet unused condition-specific features. Before ending each trial, we confirmed that participants were satisfied with the themes on their board. We logged trial times and all system interactions (e.g., button presses, note creation and deletion, code edits).

A panel with the first five RTA phases (familiarizing, coding, generating initial themes, developing and reviewing themes, defining and naming themes) remained visible in the bottom-left corner throughout. 

\paragraph{Exit Survey} After each task, to assess engagement with their own analysis, we asked participants to recall their themes and explain each in 2--3 sentences. To establish minimal engagement with the dataset, we asked them to answer four multiple-choice attention checks. Participants completed the NASA Task Load Index (TLX) and System Usability Scale (SUS) to assess workload and usability, respectively.

Following~\citet{draxler2024ai}, participants rated sense of ownership, control, and leadership on visual analogue sliders with extremes labeled ``Me'' and ``AI.'' We also administered the 13-item Sense of Agency scale~\cite{tapal2017sense} with questions re-phrased to apply to using our system. 

We conclude with six self-reported Likert measures and five free-text questions. 
The self-reported measures asked to what degree participants felt: (1)~that they found evidence easily; (2)~their themes were connected to the text; (3)~confident in their themes; (4)~that they understood the complexities of the dataset; (5)~the tool helped them notice connections; (6)~that they would like to use the tool in their own work. The free-text questions asked what the participant felt was easy or difficult during the task, what surprised them, and if they had any suggestions or comments.

\paragraph{Interview} Each session concluded with an open-ended discussion, always beginning by asking participants to describe the difference between the two conditions they experienced. The interview was recorded and transcribed for later analysis.

\subsubsection{Board Analysis} 
In order to assess analysis quality and participants' connection to their analysis, we used two evaluation metrics.

\paragraph{Theme Recall and Board Quality Assessment} 

We suspected that reliance on proactive-AI would cause participants to engage less in their analysis. To test this, immediately following each session in the post-task questionnaire, we asked participants to write their final themes by name and describe each briefly in an open-ended response field. 

The first author prepared a condition-blinded copy of these responses with their corresponding boards 
for an expert rater to evaluate (a co-author and academic who teaches qualitative analysis). The first author provided 
a grading rubric adapted from MUC-5~\cite{chinchor1993muc5} to measure write-up accuracy (see Appendix~\ref{app:muc5} for details). 
During evaluation, the rater also provided an expert rating of analysis quality from 1--7.
This rater knew the context of the study, but had no knowledge of the participant assignment. As both the scoring scheme and evaluation are nonstandard, we treat the results here as exploratory and suggestive. 

\subsubsection{Semantic Diversity} To capture the effect of condition on the diversity of themes generated during the analysis, we generate two embeddings-based diversity metrics:~an intra-participant metric---capturing the diversity of one's \textit{own} ideas, given an engine condition; and an inter-participant metric---capturing how diverse one's analysis is when compared to the others given that same condition (Appendix~\ref{app:semantic}).

\subsubsection{Quantitative Analysis}
To compensate for the partial within-subjects design, we fit a linear mixed effects model to each variable of interest, setting condition and presentation order as interacting fixed effects, dataset as an additive fixed effect, and participant as a random effect. We fit the model in R using lme4~\cite{bates2010lme4} and emmeans~\cite{emmeans} and the following formula: $\texttt{dv} \sim \texttt{condition\_label} * \texttt{session} + \texttt{dataset} + (1 | \texttt{participant})$. Degrees of freedom are estimated using the Satterthwaite method. For omnibus tests showing significance, we test pairwise contrasts using emmeans and Tukey-correct for multiple comparisons.

\subsubsection{Qualitative Analysis} 
The first author analyzes responses from the free-text questions, as well as transcripts of the trials and exit interviews---all of which he personally conducted---to construct themes using reflexive thematic analysis. 

\paragraph{Positionality Statement} The first author is an HCI graduate researcher, and designer and builder of Spot, which we also use for this analysis. He is a novice RTA practitioner whose understanding of the method comes from literature review in preparation for this study, from discussion and consultation with the senior author who is an expert in qualitative analysis, and from observing our 18 participants analyze the same pedagogical datasets. His understanding of RTA has thus developed in large part through this research process and in developing this analysis. 
He keeps a reflexive journal throughout the analysis, written in Spot. The first author is naturally aware of the research hypotheses, as well as the strengths and flaws of the tool and experiment, which may influence his analysis.

\section{Findings}

We carefully considered the ways in which to present our findings. As our work uses mixed-methods, mixing positivist experiment design and interpretivist analysis, we felt it best to present both side-by-side, foregrounding qualitative findings for general patterns and comparing/contrasting them to quantitative results. %

\subsection{Themes from Trials and Interviews} \label{sec:qual-findings}
Qualitative researchers are not a monolith, and in our data we discover a spectrum of ideas not only about AI in analysis, but of the nature of analysis itself. This spectrum is reflected particularly in reactions to the proactive AI condition. 
We report four themes.

\subsubsection{Proactive-AI Trades One Form of Labor for Another}

Participants are split on the importance of labor---some believe that labor matters in coding and grouping (P7, P8, P10, P15, P17); others see these as rote tasks well-suited to automation (P1, P3, P6, P14). Both see reviewing the proactive-AI suggestions as work (P3, P4, P6, P7, P12, P18).
\paragraph{Labor is the substance of reflexivity} For some, automation is anathema to reflexive analysis (P7, P10, P15, P17). Participant P7 explains this perspective well:~\textit{``Qualitative analysis is reading and rereading and rereading and rereading, and that's why I transcribe manually my interviews [\ldots] 
qualitative analysis has no way of accelerating it. Like, if you try to accelerate it, you lost part of the process, which is tedious.''} This position can also be understood from a practical lens. Participant P10 explains that manual coding embeds an essential positionality: \textit{``I think I'd be quite uncomfortable just, like, from the start generating [codes], 
[\ldots] 
the whole point is that it comes from you and your experience.''}
\paragraph{Effort saved in coding is lost to manual review} The proactive-AI condition saddled participants with extra work (P4, P7, P12, P18) which P18 calls out directly: \textit{``Difficult to adjust or modify after a large number of codes/clusters/themes had been produced since this entails a large amount of manual work.''} This is especially true when the analyst feels misaligned with the interpretation: \textit{``I don't want to like, the themes I have already don't\ldots are not aligned with this. And then it means I have to go back and trace back all the stuff [\ldots] so it's giving me extra work to try to detangle them again''} (P7).

\subsubsection{AI Does Not Interpret, It Summarizes}
Participants commented on the ``generic'' quality of the proactive-AI generated codes (P3, P6, P8, P10, P14, P18), though this was not always seen as negative.

\paragraph{Summary codes are just fine} Participants who liked proactive-AI tended to speak about coding as a kind of summarization task that AI makes easy (P1, P3, P6, P14):~\textit{``Generating codes was easy because the system could quickly summarize the articles into succinct codes''} (P3). Participant P14 provides insight into why this might be so: \textit{``I think I could get behind the automatic coding thing [\ldots] because sometimes coding can feel kind of, like, redundant, because it's somewhat, like, just paraphrasing\ldots''}. From this perspective, reducing the dataset into codes is welcome, as P6 explains, because it provides more raw material for thoughtful manipulation: ``\textit{Okay, this is fun! So now I'm gonna do it [generate codes] for the other documents, so that I have more code to play with.}''
\paragraph{Summarizing is exactly the problem} Other participants singled out summarizing as why proactive-AI could never work for them (P8, P10, P18):~\textit{``This is a problem we have\ldots I have with generative AI in general, like, it's\ldots they summarize the theme, but they don't interpret it, and they don't use a really critical view on it''} (P8); 
\textit{``The main themes were largely grouped by the system. I think they felt more like platitudes''}  (P18).
\paragraph{Proactive-AI is objective/lacks positionality} Participant P8 posited that proactive-AI is objective because it lacks positionality:~\textit{``\ldots because of a reflexive process, you would put a little bit of yourself in your way of interpreting the documents, and so it will be biased and subjective and everything, but, like, the AI\ldots like, seems really objective in the way they describe the theme.''} The consequence is an ``unimportant'' analysis (P4, P10, P18): \textit{``When I was doing the first analysis [proactive-AI], and it suggesting things like gender difference, I'm like, I don't care about this [\ldots] This is so broad, and I don't know if that's the point, it just seems, like, unimportant''} (P10).

\subsubsection{Subordinate AI Invites New Perspectives}

\paragraph{Baseline and proactive as unsurprising} If participants considered the proactive-AI analysis to be obvious (P4, P10, P18)---like P4, \textit{``I think i would come up with these themes given sufficient time\ldots''}---many participants likewise reported being unsurprised by their themes in the baseline condition (P1, P4, P5, P9, P10, P11). Participant P4 again:~\textit{``(Did anything surprise you?) Not really, I think that I would have the same themes if I coded them in Atlas or spreadsheet.''} 

\paragraph{Retrieve feature (subordinate-AI) makes it easy to find connections} 
Multiple participants called out the Retrieve feature as making it easy to find connections (P2, P3, P5, P6, P13): \textit{``Easy to find connections to other quotes or codes [\ldots] 
by using the ``Retrieve'' functionality''} (P3); \textit{``The retrieve option was extremely useful and surprising, so I like that a lot''} (P2). The same participant noted that, even if they didn't always accept its suggestions, Retrieve provided a new perspective that was useful: \textit{``yesss I think when I used the retrieve option, although not everything was connected to what I was thinking but it opened new ways of thinking for me.''}

\paragraph{Flags (subordinate AI) draw renewed attention to developing themes} Participants reported being compelled to reconsider themes containing AI-flagged notes in the subordinate condition (P11, P16); though this did not always lead to taking action. Participant P16 commented on this phenomenon positively:
~\textit{
``There was one instance where I was like, yeah, actually [\ldots] maybe I'll make this a theme, maybe I won't. Or maybe I need to break this out into a separate [themes]. I remember going, like, well, I think this is\ldots it picked up on something.''} This occasionally had a confirmatory effect, as in P11's analysis:~\textit{``I was surprised when the tool picked up that I had an inconsistency in one of my themes around the same time I did.''}

\subsubsection{Loss of Control Leads to Loss of Investment} \label{sec:loss-of-control-investment}
In the proactive-AI condition, some participants discussed feeling overwhelmed by the pace of AI-intervention and the volume of suggestions (P4, P7, P12, P17), leading to a sense of disengagement from both the dataset and the analysis (P7, P15, P17).

\paragraph{Volume and pace of proactive-AI-generated change as overwhelming} 
Despite being able to stop the generation at any time, participants like P4 reported feeling \textit{``overwhelmed with the sheer number of codes''} in the proactive-AI condition. \textit{``I actually\ldots I find this very hard to work with. 
[\ldots] It was almost like I couldn't find, like, an intellectual or spatial path back into engaging with the material''} (P12). Participants reacted similarly to the proactive grouping function (P10, P15, P17): \textit{``And I don't really like the group themes. I think it's jumping ahead, like, it's\ldots it's too\ldots it's too fast, you know?''} (P17).

\paragraph{Proactive AI leads to a loss of immersion and causes researchers to check out}
Users expressed feeling pushed out of their analysis and the dataset in the proactive condition (P7, P12, P15, P17). Participant P15 describes this in terms of RTA:~\textit{
``\ldots Clarke and Braun, where it's all about, like, really being reflexive, really thinking through and immersing yourself in the data. I didn't feel like that one bit [\ldots] I found myself not really caring much about the results/the codes.''} Many researchers expressed consciously disengaging from the task after too much proactive-AI intervention (P7, P15, P17). Participant P17 makes this explicit: \textit{``It was too much, there was not a clear beginning point or narrative or anything, and I just kind of checked out.''} 

\paragraph{Sense of control and ownership modulates engagement}
Engagement also seems to be modulated by researchers' sense of ownership and control, as P7 explains: \textit{``I will not push myself and I'm not going to be like, challenging, because it's not mine anymore.''} 
By contrast, these same participants reported feeling engaged with the subordinate-AI condition where they felt in control (P6, P7, P15, P16): \textit{``Version one [subordinate AI] where it was very controlled by me, and then I was just using the AI a little bit here and there, I felt very willing to engage with it\ldots''} (P15); \textit{``the second condition felt more like, okay, I was in charge, and honestly, that's more fun to me''} (P6). On the other hand, those that were more amenable to automation in the coding process did not mind ceding control to the system (P1, P3): \textit{``You want to check for sense of control. It sounds like the first one [proactive-AI] is lower, but again, I actually prefer the first one''} (P1).

\subsection{Quantitative Results}
\subsubsection{Participant Logs}
\begin{figure*}[t]
  \centering
  \includegraphics[width=\linewidth]{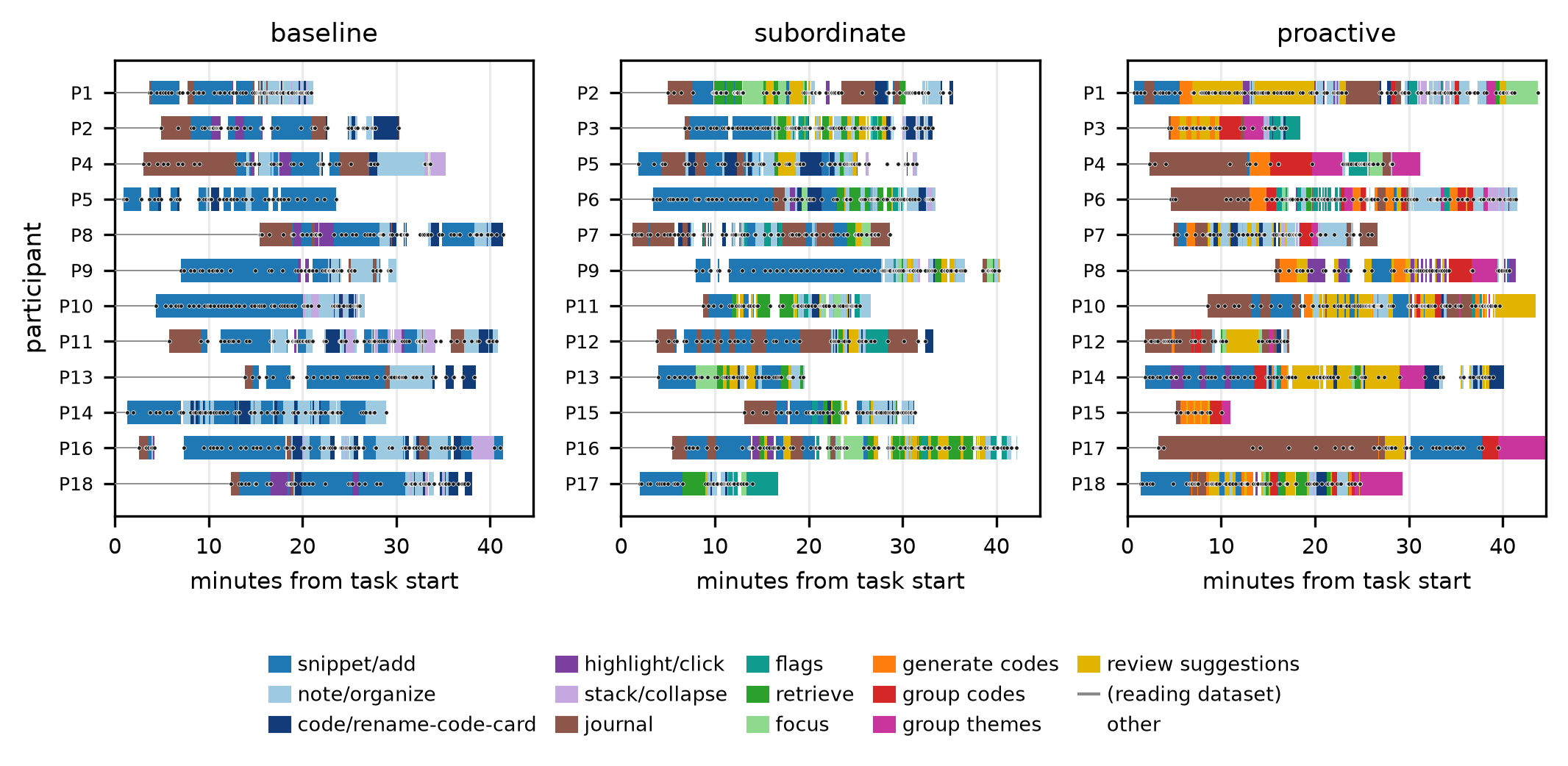}
  \caption{Participant logs comparing user activity across conditions: Bar segments indicate time interacting with a feature family, with feature indicated by segment color; black dots indicate individual clicks. In Subordinate-AI trials, participants add and organize text-extracts first (blue features) before moving to the AI features (in green). Proactive trials are characterized by reviewing AI-suggestions (in yellow), and journaling to communicate with the AI backend (brown).}
  \label{fig:interaction-timeline-row}
  \Description{Three panels of per-participant timelines, one per condition, showing which features each participant used over the task. Baseline and subordinate timelines are dominated by blue coding and organizing segments, with subordinate adding green AI-feature segments in the second half. Proactive timelines are dominated by orange, red, and magenta AI-generation segments and long yellow review segments.}
\end{figure*}

\paragraph{Workflows by condition} Figure~\ref{fig:interaction-timeline-row} shows the log timelines of feature use by participant across conditions. Baseline and subordinate workflows (left and center plots) follow a similar basic trajectory:~begin by reading the dataset (gray line) followed by a journal entry (brown); or by coding (blue); then organize notes (light blue). Those in the subordinate condition will then typically engage with the subordinate-AI features (shades of green). Towards the end of the trial participants may collapse stacks (light purple) as they are making themes. The proactive workflow (right) is markedly different. Users spend an extended time in the journal (many attempted to use the journal to communicate with the AI backend), followed by proactive-AI features (in orange, red, pink) and reviewing suggestions (yellow).

\paragraph{Trial Times} Participants used most of their allotted time to analyze. Trials took an average of 32.2 minutes per trial; and each condition lasted approximately the same amount of time on average. The shortest and longest trials were in the \textit{Proactive} condition, 11 and 45 minutes respectively. Despite being stopped by the experimenter at 40 minutes, not all participants clicked \textit{End Trial} in a timely fashion; others needed a minute to finalize their boards.

\subsubsection{Validation Measures}
\paragraph{Attention Check} Participants read and understood the datasets. All participants answered at least 3 of 4 of our attention check questions correctly, with the majority scoring 100\% in all conditions.

\begin{table}[t]
\centering
\resizebox{\linewidth}{!}{%
\begin{tabular}{@{}lr|rrrrrrr@{}}
\toprule
Condition & n & Avg minutes & Time range & Attn.\ check & SUS & NASA-TLX & Theme Recall (F1) & Board quality \\
\midrule
baseline & 12 & 33.2 (7.0) & 21.1--41.4 & 3.92 (0.29) & 78.8 (7.9) & 45.0 (11.4) & 0.85 (0.19) & 3.67 (1.30) \\
subordinate & 12 & 31.0 (7.5) & 16.7--42.2 & 3.83 (0.39) & 74.0 (16.0) & 48.8 (12.4) & 0.79 (0.28) & 4.08 (1.38) \\
proactive & 12 & 32.4 (11.9) & 10.9--44.6 & 3.83 (0.39) & 70.8 (11.2) & 46.0 (14.2) & 0.70 (0.21) & 4.67 (0.98) \\
\bottomrule
\end{tabular}%
}
\caption{Trial time, attention-check score (out of 4 points), usability (SUS), workload (NASA-TLX), and blinded rater assessment (F1, board quality) by condition. Numbers in format mean (SD).}
\label{tab:combined}
\end{table}

\paragraph{System Usability (SUS)} All three versions of the engine were considered highly functional. The proactive condition receives the lowest mean rating at 70.8 out of 100 (\textit{ok} to \textit{good}~\cite{bangor2009determining}); baseline receives the highest score at 78.8 (\textit{good} to \textit{excellent}). The difference is not significant.

\paragraph{Workload (NASA-TLX)} There was no significant difference in workload between conditions.

\subsubsection{Semantic Diversity}
\begin{figure*}[t]
  \centering
  \includegraphics[width=\linewidth]{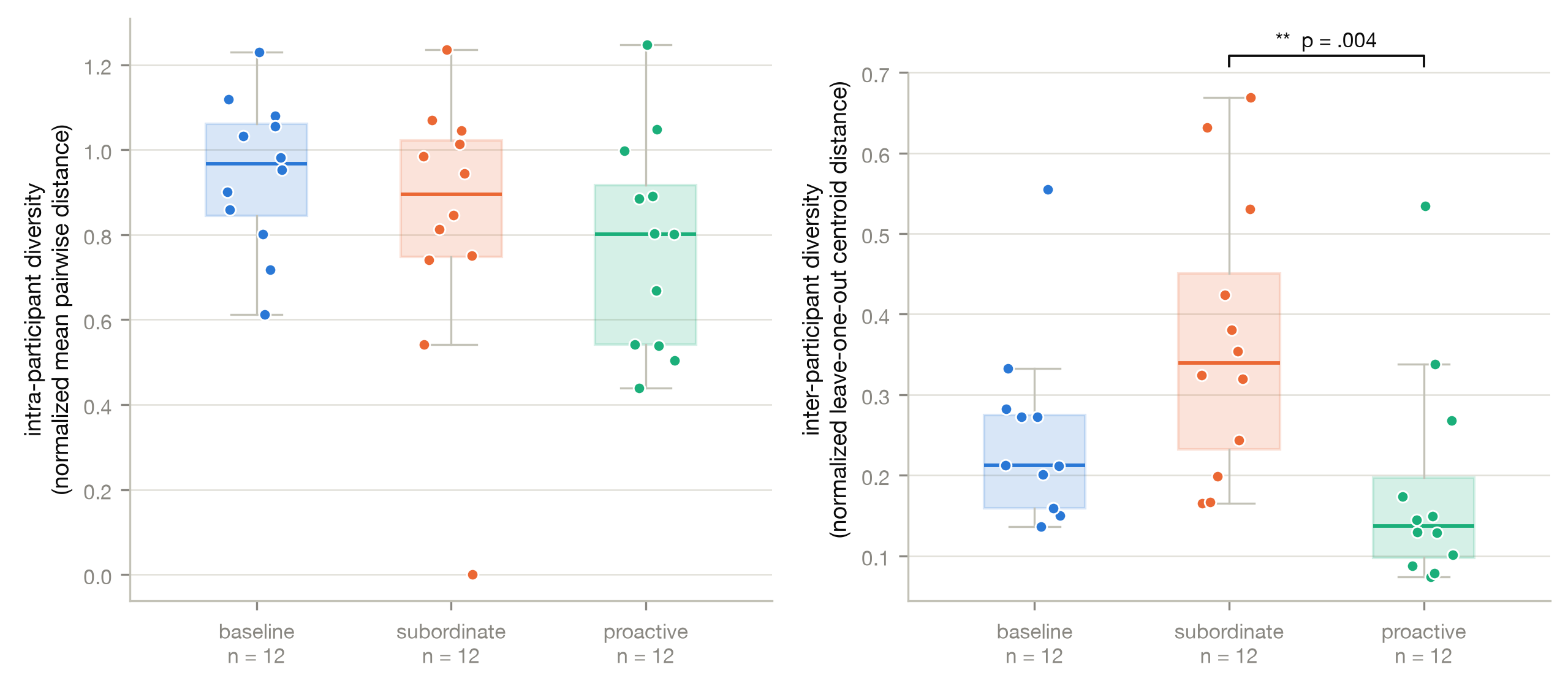}
  \caption{Intra- and inter-participant semantic diversity as dataset-normalized cosine distance.}
  \Description{}
  \label{fig:diversity}
  \Description{Two box plots of semantic diversity by condition, 12 points each. Intra-participant diversity (left) overlaps heavily across conditions. Inter-participant diversity (right) is highest for subordinate AI, and a bracket marks it as significantly higher than proactive AI, p = .004.}

\end{figure*}

Subordinate-AI leads to more semantically diverse analyses than proactive-AI, being roughly twice as diverse as proactive boards, and 18\% more diverse than a typical theme-to-theme distance within one dataset ($F(2, 29.0) = 6.26$, $p = .006$; $\Delta = 0.18$, 95\% CI $[0.05, 0.31]$, $p=.004$). Condition has no significant effect on intra-participant diversity; see Figure~\ref{fig:diversity}.

\subsubsection{Ownership, Control, Leading and Agency} 
\begin{figure*}[t]
  \centering
  \includegraphics[width=\linewidth]{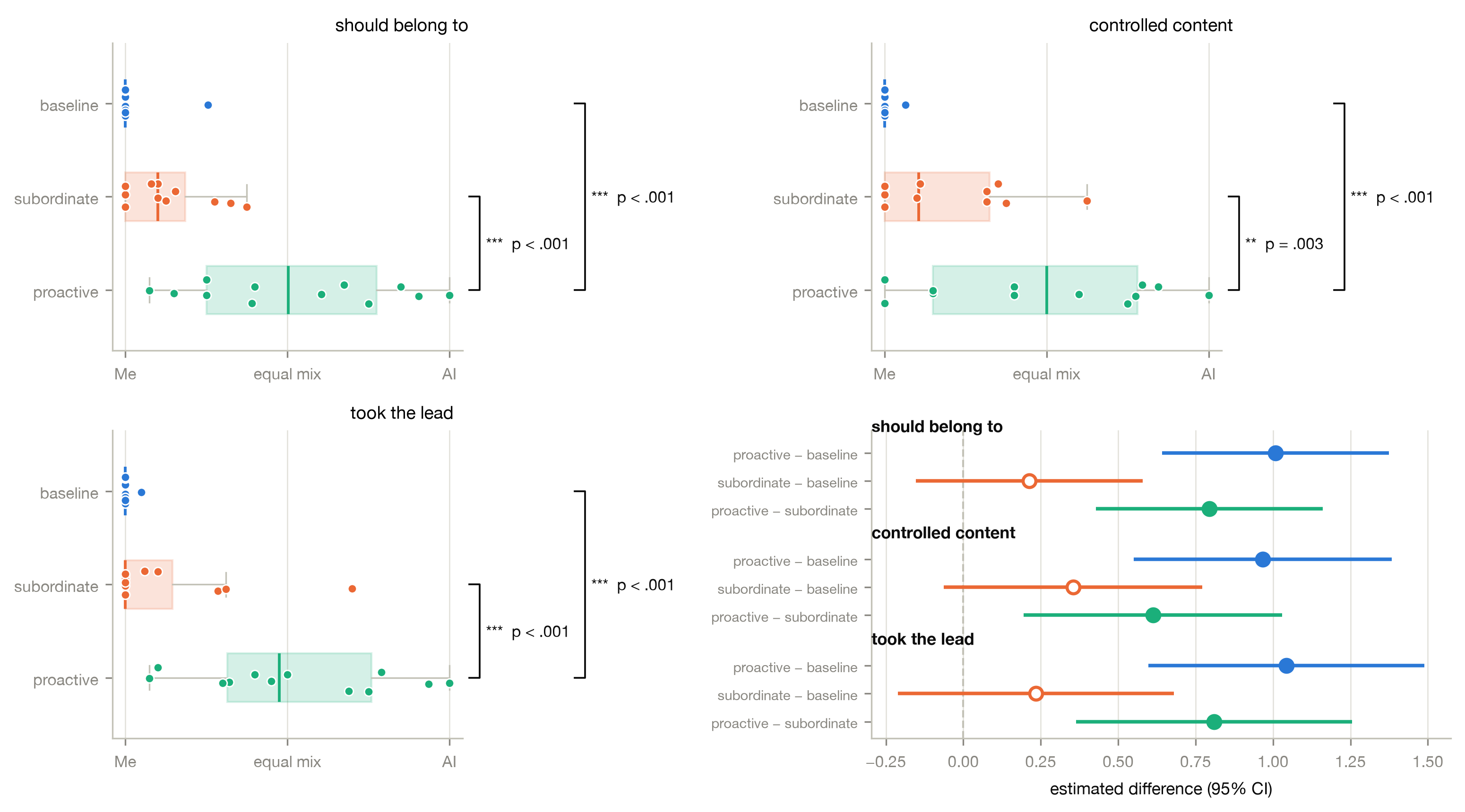}
  \caption{Shared sense of user-AI ownership (upper left), control (upper right), and initiative (lower left); significant differences are indicated with brackets. Pairwise contrasts and 95\% confidence intervals (Tukey-corrected) are in the lower right.}
  \Description{}
  \label{fig:ownership-composite}
  \Description{Three horizontal box plots of ratings on a scale from Me to AI, for who the analysis should belong to, who controlled content, and who took the lead, plus a plot of pairwise differences. Baseline ratings cluster at Me and subordinate ratings near Me, while proactive ratings center near equal mix, significantly closer to AI than both other conditions.}

\end{figure*}

\begin{figure*}[t]
  \centering
  \includegraphics[width=0.9\linewidth]{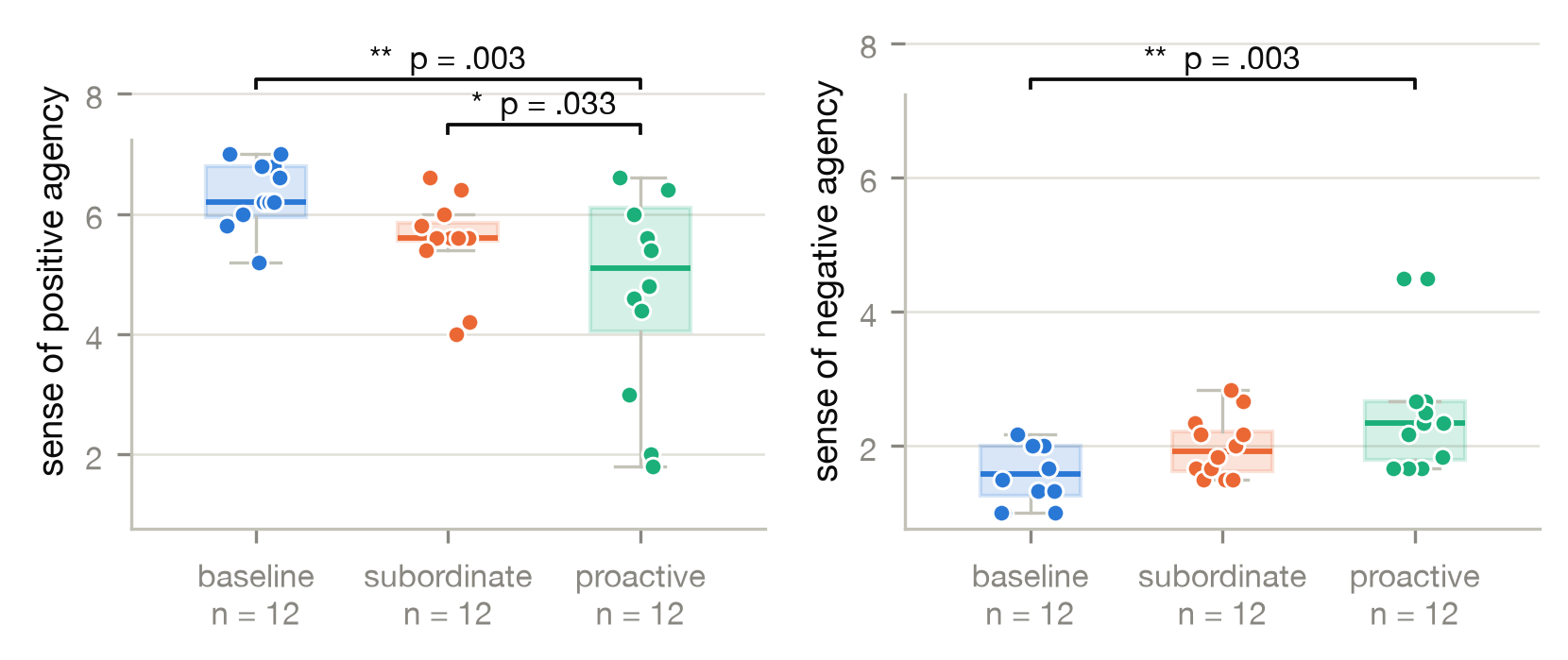}
  \caption{Effect of condition on sense of positive agency (SoPA; left) and sense of negative agency (SoNA; right); significant differences indicated in brackets. Proactive-AI reduces SoPA compared to both subordinate-AI and baseline; it increases SoNA (i.e., feeling a lack of control) compared to baseline.}
  \Description{}
  \label{fig:agency}
  \Description{Two box plots of sense of agency by condition. Positive agency is highest for baseline, slightly lower for subordinate, and lowest and most spread out for proactive. Negative agency is lowest for baseline and highest for proactive. Brackets mark significant differences.}
\end{figure*}

Participants in the proactive AI condition perceived that AI took more of a leadership role across all ownership and agency measures (Figures~\ref{fig:ownership-composite} and~\ref{fig:agency}):~they rated their self-perceived ownership ($F(2, 29) = 25.63$), control ($F(2, 29) = 16.76$), and leadership ($F(2, 29) = 18.40$; all $p < .001$) of the QDA process significantly towards ``AI'' compared to both baseline and subordinate conditions, in all measures (after FWER correction), at $p = .003$; contrasts range from $\Delta = -0.61$ to $-1.04$ (Figure~\ref{fig:ownership-composite}). Ratings are on a scale from -1 (meaning ``all me'') to +1 (meaning ``all AI'').

They also felt a significantly greater sense of positive agency (SoPA; $F(2, 15.7) = 8.34$, $p = .003$) in the baseline and subordinate conditions, compared to proactive ($p{\le}.033$); and a lower negative agency (SoNA; $F(2, 19.9) = 7.51$, $p = .004$) in baseline, compared to proactive ($\Delta = -0.99$, 95\% CI $[-1.65, -0.34]$), at $p{=}.003$. 
By contrast, in every comparison, subordinate-AI does not differ significantly from baseline.

\subsubsection{Subjective Measures}
Participants reported understanding the dataset less in the proactive condition than in baseline ($F(2, 29.0) = 4.16$, $p = .026$; $\Delta = 1.67$, 95\% CI $[0.20, 3.13]$, $p = .023$), and were less inclined to use proactive-AI in their own work than subordinate-AI ($F(2, 18.1) = 4.61$, $p = .024$; $\Delta = 1.50$, 95\% CI $[0.23, 2.77]$, $p = .019$).
Despite a significant omnibus ($F(2, 13.7) = 3.83$, $p = .048$), no pairwise contrast of ``noticing new connections'' survives correction.%

\begin{figure*}[t]
  \centering
  \includegraphics[width=\linewidth]{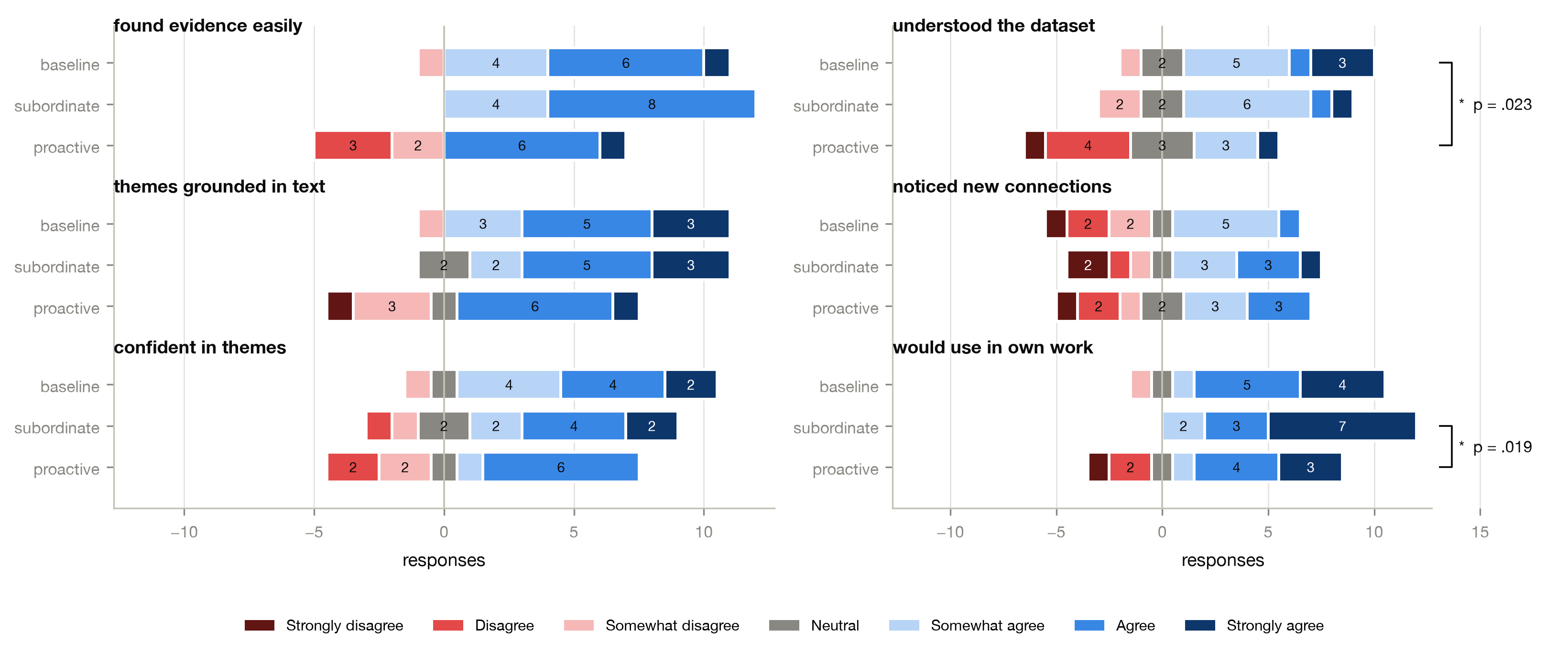}
  \caption{Self-reported subjective measures by condition; significant differences are indicated with brackets.}
  \Description{}
  \label{fig:tool-items}
  \Description{Diverging stacked bar charts of agreement with six statements, by condition, with disagreement extending left and agreement right. Proactive AI draws the most disagreement across items. Brackets mark two significant differences: understanding the dataset (baseline vs. proactive, p = .023) and willingness to use the tool (subordinate vs. proactive, p = .019).}
\end{figure*}

\subsubsection{Board Analysis}
Condition had no measurable effect on board-to-writeup agreement or expert-rated board quality. 
Baseline had the highest board-to-writeup agreement (mean=0.85, STD=0.19) and proactive had the lowest (mean=0.70, STD=0.21). Expert ratings have the opposite trend; proactive boards received the highest subjective ratings (mean=4.67, STD=0.98) and baseline boards had the lowest (mean=3.67, STD=1.30).

\section{Reflections on using \system{} to analyze user study findings about \system{}} \label{sec:meta-findings}
The first author kept a reflexive journal throughout the qualitative analysis process, which he performed in \system{} using the subordinate AI condition (i.e., the proposed system) over the course of 11 days. In this section the first author writes in the first person, following the conventions of autobiographical design~\cite{sengers2012autobiographical}. 

\paragraph{Reflexive Reflexive Thematic Analysis Analysis} I found myself coming to a deeper understanding of RTA, and of the practical idiosyncrasies expressed by participants, by going through the motions of this analysis. I was often tempted into ``bad'' practices, like coding before being fully familiarized with the data (though I justified this practice to myself by having been present for all interviews).
\begin{quote}
    As I code I am finding myself getting locked into a priori theories that are coming into shape in my mind---and I can feel myself wanting to ignore or skew passages that don't cohere. Is this bias or positionality. (Day 10)
\end{quote}

\paragraph{AI-Trust} Having a personal stake in this analysis, I was surprised by the extent to which I was reluctant to use some AI features, even of our good faith subordinate system. 

\begin{quote}
Interestingly enough, I find myself avoiding the ``Retrieve'' tool that I pushed on our participants [\ldots] I will have to play with it (Retrieve) [sic], but at the moment I just don't trust what it will do. (Day 4)
\end{quote}

As the analysis scaled, I came to embrace the idea of Retrieve as a quality check, as some participants had suggested they might do.

\begin{quote}
There is a code here, ``awareness of debate about GenAI in qualitative research''---and while I have just one extract, I know I've seen this multiple times. Perhaps I neglected to code them properly. This is absolutely the time when I would want to search back over my dataset. %
(Day 11)
\end{quote}

\paragraph{Flags} Flags seemed to have the effect of a cognitive scaffolding or guardrails early in the analysis, and kept me honest. Though I found it led to a certain friction that I hadn't anticipated.

\begin{quote}
The flags have this unintended side effect, where I play this like whack-a-mole game renaming codes to try to get a code specific enough that the system will stop flagging it. To a certain extent it's helpful, because I feel it calls me out on ambiguous labels that I would have a hard time parsing later; or likewise ``lazy'' coding where I put things sort of in the wrong place. At the same time [\ldots] I find it hard to get momentum with the flags on, because I am preoccupied with the idea of being judged. (Day 4) 
\end{quote}

I am reminded here of Carl Rogers' necessary condition for creativity, that one must develop an internal locus of evaluation~\cite{rogers1954toward}. I later refined the engine to have a toggle to show or hide flags, which I found useful to keep up momentum. 

Towards the end of the analysis, when some extracts were deeply nested in sub-themes, I found the flag feature particularly useful to unearth extracts that had been taken too far adrift in one cluster or another, that had more unique information to offer to the analysis.

\begin{quote}
Having completed a first pass of this analysis, I turned on the flags and it nailed it. 
I had a note ``sense of control leads to a sense of engagement'' which had been incorrectly placed in ``ai negatively affecting analysis''; I can tell by my own coding I would not have intended for it to end up here. It's a beautiful quote as well, glad to have rescued it\ldots (Day 11)
\end{quote}

\paragraph{Spot on Design Choices} Though I am a neophyte to RTA, I could not imagine attempting an analysis of this scope without being able to rapidly iterate between views. 
As my spatial organization evolved, so too did my use of note colors, which we had debated 
fixing in a one-to-one relationship with clusters. We decided to leave colors as unopinionated, which I came to appreciate.

\paragraph{Experiencing \system{}{} After Designing a Study on \system{}} Perhaps my greatest takeaway from this process is that I was able to experience something that none of our participants experienced---using \system{} over a long time, on a large corpus whose data are meaningful to me. Not having experienced the formative prototype (\S~\ref{sec:formative-prototype}) it seems I had the opposite experience; my appreciation for the system deepened with scale---something that deserves attention in future work.

\section{Discussion} %

In our introduction, we raised the question of \citet{greenhalgh2026}: ``How might we meaningfully distinguish between AI-led analytic practices that displace interpretation and human-led practices in which AI is strictly subordinate?'' Responses to the AI for QDA rejection letter also wondered about how to thoughtfully integrate AI, without displacing human leadership~\cite{friese2026beyondbinary}.

Our study findings offer some insights. They suggest that, indeed, \textit{how} AI is integrated matters:~the shortcut of proactive AI in QDA \textit{can} cause people to lose the sense of ownership and understanding of their analysis; and it stifled the diversity of themes made across participants. 
By contrast, less heavy-handed AI features designed to remain ``subordinate'' to human practice \textit{can} only minimally affect researchers' perceptions of ownership, control, and agency, offering a middle-ground between no-AI and proactive-AI extremes. We also have evidence to suggest subordinate AI in QDA could potentially even \textit{enhance}, rather than diminish, the diversity of themes across researchers, compared to proactive AI, and follow-up research might investigate how and to what degree.

This last point is important, and is preliminary evidence towards a hypothesis that neither letter nor counter-letter wrote about, and that we too never suspected: that thoughtfully integrated AI might actually enhance \textit{interpretivist diversity} in QDA, perhaps by amplifying researcher ``hunches''~\cite{charmaz2006constructing}. Our results here are too tentative to speak authoritatively on that potential, but future work might explore it.

Our qualitative findings also paint a complex picture that resembles the research community's spectrum of opinions on AI for QDA~\cite{friese2026beyondbinary, werejectuseaiqual, schroeder2025llmsqualresearch}. Overall, researchers' reactions to our AI conditions seem a function of their view of the role of labor in inductive QDA:~one extreme believes labor to be the very substance of reflexivity itself, while others have a spectrum of opinions of what might be reasonably handed off to a machine (another finding consistent with~\citet{schroeder2025llmsqualresearch}). Toyama's amplification theory~\cite{toyama2011technology}, that technology tends to \textit{amplify} existing human capacity rather than change it, is relevant here. 
\subsection{Proactive AI shifts effort in QDA, but does not necessarily reduce it}
One surprise was that we found no significantly lower workload in the proactive AI condition (Table~\ref{tab:combined}). Though participants could at any moment state they were finished with their analyses, task time was also very similar across conditions.
Examination of the sessions (Figure~\ref{fig:interaction-timeline-row}) reveals that, using proactive AI, participants' work shifted from manual coding and thematic analysis to double-checking the AI's work (see the yellow bars indicating ``review''). This is the \textit{irony of automation}, i.e., the notion of trading effort-saved in completing tasks to effort-spent in reviewing tasks~\cite{bainbridge1983ironies}. Only one participant clicked through the proactive features (code, group, theme) like an assembly line; and even then, they were not so much blown away as apathetic: \textit{``\ldots I really found myself glossing over it.'' (P15)} If much of the promise of AI for QDA is in saving time, our results suggest that this time-saving may be an illusion for researchers who otherwise want to inspect the AI's work, at least in a 40-min.\ session.

\subsection{Agency Modulates Ownership Through Engagement}
Sense of ownership (SoO) and Sense of Agency (SoA) are known to reinforce each other~\cite{braun-ownership-agency-2018}. %
While some users did not mind giving up control, those for whom control was taken away (reflexivity is labor) voiced a feeling of being pushed out. Metrics on agency corroborate this picture. Those using proactive-AI felt significantly less ownership, control, and sense of leadership than baseline (Figure~\ref{fig:ownership-composite}).
Our qualitative data suggest an important consequence of this sentiment---users felt ``pushed out'' of the analysis, and disengaged (\S\ref{sec:loss-of-control-investment}).

We see this phenomenon at play in our quantitative data. Participants using proactive-AI had, on average, the lowest ability to recall their themes. This is corroborated by participants' own self-reported understanding of the dataset, which was significantly less in the proactive condition compared to baseline (Figure~\ref{fig:tool-items}).

Why then, did participants using subordinate AI stay engaged with their datasets and with their boards? \textit{Cognitive forcing functions} offer one possible mechanism. \citet{gajos2022people} find that when participants are given AI assistance in the form of explicit directives (e.g., ``choose answer \textit{X}''), they are less likely to develop \textit{incidental learning}, a proxy for cognitive engagement with their material. They mitigate this effect by providing a less ``proactive'' alternative (in our framing):~an AI assistant that explains the \textit{reasoning} around a particular problem without making any explicit recommendation. \citet{buccinca2021trust} frame this family of solutions as \textit{cognitive forcing functions}:~rather than providing assistance up front, a system may provide explanations \textit{on demand}, or \textit{in response} to user actions. When compared to direct AI assistance, forcing functions reduced over-reliance on the assistant---though they were less preferred by participants, a pattern that we do not see in our data; subordinate AI was significantly more preferable (Figure~\ref{fig:tool-items}). These methods have been shown to increase engagement, which we propose will preserve reflexivity (i.e., not preclude it) in the face of intelligent assistance. We propose this claim though, to the best of our knowledge, this connection has not been established explicitly.

\subsection{Limitations}
Our work has some limitations. Most notably, we elected to observe participants performing RTA in a limited time-frame (40 min. per session) on small, novel datasets; this may not capture the full benefits and limitations of \system{} for qualitative research projects. 
Future longitudinal studies could also investigate how AI features are adapted, or dropped, over time. What's more, the curious trend that proactive-AI boards were given the highest ratings may partly reflect a known time-limitation effect, in which AI assistance produces short-term gains that do not hold up over longer engagements~\cite{zhi2026timeconstraints}---a longer experiment may tease out these effects.
Some qualitative researchers may understandably take issue with our mixing of quantitative and qualitative methods, and the attempt to test the effect of different AI features on interpretivist analyses in a controlled experiment. Participants were also aware of the author's role in designing the system, which may have softened their criticism in interviews, and participants who reject AI may have self-selected out of our study. We also explored only one particular instance of ``subordinate'' AI---there may be others, such as ensuring methodological congruence in write-ups (\S\ref{sec:design-goals})---and one particular ``proactive'' AI; future work could seek to chart a spectrum of AI features for QDA and their impact on analysis in a factorial design.

\subsection{Conclusion and Comparison of Findings to the Historical Debates on Computer Technologies in QDA} \label{sec:history}

The current debates in AI for QDA bear striking resemblances to past ones. For computers' role in QDA in the 90s, fierce debates among qualitative researchers centered around ``the issue that the computer comes to control research---encouraging or even forcing the researcher into adopting certain procedures,'' which, they feared, would lead to ``the alienation of the researcher from his/her data''~\cite{buston1997qualdebatescomputers}. %
Indeed, a key 1997 paper by \citet{buston1997qualdebatescomputers} is a sibling to our structure:~it presents a novel tool for QDA, but the focus of the paper became a meta-discussion of how its design choices afforded and constrained different types of interpretivist qualitative analysis. In analyzing their tool, Buston summarizes how the past QDA debate concluded:

\begin{quote}
    ``The central thread running through the CAQDAS debate has been around the influence this software has on the way in which qualitative analysis is carried out. The extremes of this debate have been presented as: [software] having the autonomous power to make methodological change, versus [software] not changing anything at all about the way in which researchers work\ldots %
    The consensus is [now] that [CAQDAS] are neither monstrous nor neutral, but that they affect some moderate degree of influence on the process of analysis.''~\cite{buston1997qualdebatescomputers}
\end{quote}

\textit{Affect some moderate degree of influence} characterizes our findings well. We cannot claim here that subordinate AI exerts \textit{no} influence. Yet, certainly computer systems themselves, with or without AI, also exert some influence, and have for decades. Ultimately, computers were embraced by qualitative researchers. However, how the last debate concluded was instructive---by shifting attention away from specific technologies back to the integrity and responsibility of the human analyst:~\textbf{``What is important is for the researcher to be aware of why he/she is doing things, and to ensure that these things are not just being done because the package can do them, quickly and easily''}~\cite{buston1997qualdebatescomputers}.

Yet there is nuance here, which speaks to the importance of \textit{how} AI is integrated. One might be tempted to conclude: ``It's not about the tools, but how people use them.'' But do the tools \textit{fight} users in their practices---actively preventing or constraining interpretivist practice? Consider the proactive baseline~\cite{sharma2025details}: the original system simply does not offer reflexive affordances like journaling, despite claiming to support RTA~\cite{rigby2026reflexivethematicanalysishci}. Every artifact expresses a politics, a value system, that it imposes on its users~\cite{li2023beyond,winnerdoartifacts}. Thus, we agree with \citet{friese2026beyondbinary}, \citet{nguyen2026navigating}, and others that what we need are systems that seek to accurately \textit{embed} interpretivist values and methodologies in AI-powered QDA tools. And as developers at the advent of computing learned to develop QDA software that upheld interpretivist values, so too do we need to learn to live with the AI technologies we now find ourselves enmeshed with. %

\begin{acks}
This research was supported in part by the Natural Sciences and Engineering Research Council of Canada (NSERC) under Grant No. ALLRP 597614-24 and the U.S. National Science Foundation (NSF) under Grant No. 2524724. Any opinions, findings, and conclusions or recommendations expressed in this material are those of the author(s) and do not necessarily reflect the views of the National Science Foundation.
\end{acks}

\bibliographystyle{ACM-Reference-Format}
\bibliography{citations}


\begin{thebibliography}{66}

%%% the Web address.

\ifx \showCODEN    \undefined \def \showCODEN     #1{\unskip}     \fi
\ifx \showISBNx    \undefined \def \showISBNx     #1{\unskip}     \fi
\ifx \showISBNxiii \undefined \def \showISBNxiii  #1{\unskip}     \fi
\ifx \showISSN     \undefined \def \showISSN      #1{\unskip}     \fi
\ifx \showLCCN     \undefined \def \showLCCN      #1{\unskip}     \fi
\ifx \shownote     \undefined \def \shownote      #1{#1}          \fi
\ifx \showarticletitle \undefined \def \showarticletitle #1{#1}   \fi
\ifx \showURL      \undefined \def \showURL       {\relax}        \fi
% invisible to TeX
\providecommand\bibfield[2]{#2}
\providecommand\bibinfo[2]{#2}
\providecommand\natexlab[1]{#1}
\providecommand\showeprint[2][]{arXiv:#2}

\bibitem[Anakok et~al\mbox{.}(2025)]%
        {anakok2025leveraging}
\bibfield{author}{\bibinfo{person}{Isil Anakok}, \bibinfo{person}{Andrew Katz},
  \bibinfo{person}{Kai~Jun Chew}, {and} \bibinfo{person}{Holly Matusovich}.}
  \bibinfo{year}{2025}\natexlab{}.
\newblock \showarticletitle{Leveraging generative text models and natural
  language processing to perform traditional thematic data analysis}.
\newblock \bibinfo{journal}{\emph{International Journal of Qualitative
  Methods}}  \bibinfo{volume}{24} (\bibinfo{year}{2025}),
  \bibinfo{pages}{16094069251338898}.
\newblock


\bibitem[Anderson et~al\mbox{.}(2024)]%
        {anderson2024homogenization}
\bibfield{author}{\bibinfo{person}{Barrett~R Anderson},
  \bibinfo{person}{Jash~Hemant Shah}, {and} \bibinfo{person}{Max Kreminski}.}
  \bibinfo{year}{2024}\natexlab{}.
\newblock \showarticletitle{Homogenization effects of large language models on
  human creative ideation}. In \bibinfo{booktitle}{\emph{Proceedings of the
  16th conference on creativity \& cognition}}. \bibinfo{pages}{413--425}.
\newblock


\bibitem[Bainbridge(1983)]%
        {bainbridge1983ironies}
\bibfield{author}{\bibinfo{person}{Lisanne Bainbridge}.}
  \bibinfo{year}{1983}\natexlab{}.
\newblock \showarticletitle{Ironies of automation}.
\newblock In \bibinfo{booktitle}{\emph{Analysis, design and evaluation of
  man--machine systems}}. \bibinfo{publisher}{Elsevier},
  \bibinfo{pages}{129--135}.
\newblock


\bibitem[Bangor et~al\mbox{.}(2009)]%
        {bangor2009determining}
\bibfield{author}{\bibinfo{person}{Aaron Bangor}, \bibinfo{person}{Philip
  Kortum}, {and} \bibinfo{person}{James Miller}.}
  \bibinfo{year}{2009}\natexlab{}.
\newblock \showarticletitle{Determining what individual SUS scores mean: Adding
  an adjective rating scale}.
\newblock \bibinfo{journal}{\emph{Journal of usability studies}}
  \bibinfo{volume}{4}, \bibinfo{number}{3} (\bibinfo{year}{2009}),
  \bibinfo{pages}{114--123}.
\newblock


\bibitem[Bates(2010)]%
        {bates2010lme4}
\bibfield{author}{\bibinfo{person}{Douglas~M Bates}.}
  \bibinfo{year}{2010}\natexlab{}.
\newblock \bibinfo{title}{lme4: Mixed-effects modeling with R}.
\newblock


\bibitem[Bellemare-Pepin et~al\mbox{.}(2026)]%
        {bellemare2026divergent}
\bibfield{author}{\bibinfo{person}{Antoine Bellemare-Pepin},
  \bibinfo{person}{Fran{\c{c}}ois Lespinasse}, \bibinfo{person}{Philipp
  Th{\"o}lke}, \bibinfo{person}{Yann Harel}, \bibinfo{person}{Kory Mathewson},
  \bibinfo{person}{Jay~A Olson}, \bibinfo{person}{Yoshua Bengio}, {and}
  \bibinfo{person}{Karim Jerbi}.} \bibinfo{year}{2026}\natexlab{}.
\newblock \showarticletitle{Divergent creativity in humans and large language
  models}.
\newblock \bibinfo{journal}{\emph{Scientific Reports}} \bibinfo{volume}{16},
  \bibinfo{number}{1} (\bibinfo{year}{2026}), \bibinfo{pages}{1279}.
\newblock


\bibitem[Braun et~al\mbox{.}(2018)]%
        {braun-ownership-agency-2018}
\bibfield{author}{\bibinfo{person}{Niclas Braun}, \bibinfo{person}{Stefan
  Debener}, \bibinfo{person}{Nadine Spychala}, \bibinfo{person}{Edith
  Bongartz}, \bibinfo{person}{Peter Sörös}, \bibinfo{person}{Helge H.~O.
  Müller}, {and} \bibinfo{person}{Alexandra Philipsen}.}
  \bibinfo{year}{2018}\natexlab{}.
\newblock \showarticletitle{The Senses of Agency and Ownership: A Review}.
\newblock \bibinfo{journal}{\emph{Frontiers in Psychology}}
  \bibinfo{volume}{Volume 9 - 2018} (\bibinfo{year}{2018}).
\newblock
\showISSN{1664-1078}
\href{https://doi.org/10.3389/fpsyg.2018.00535}{doi:\nolinkurl{10.3389/fpsyg.2018.00535}}


\bibitem[Braun and Clarke(2019)]%
        {braun2019reflecting}
\bibfield{author}{\bibinfo{person}{Virginia Braun} {and}
  \bibinfo{person}{Victoria Clarke}.} \bibinfo{year}{2019}\natexlab{}.
\newblock \showarticletitle{Reflecting on reflexive thematic analysis}.
\newblock \bibinfo{journal}{\emph{Qualitative research in sport, exercise and
  health}} \bibinfo{volume}{11}, \bibinfo{number}{4} (\bibinfo{year}{2019}),
  \bibinfo{pages}{589--597}.
\newblock


\bibitem[Braun and Clarke(2021a)]%
        {braun2021can}
\bibfield{author}{\bibinfo{person}{Virginia Braun} {and}
  \bibinfo{person}{Victoria Clarke}.} \bibinfo{year}{2021}\natexlab{a}.
\newblock \showarticletitle{Can I use TA? Should I use TA? Should I not use TA?
  Comparing reflexive thematic analysis and other pattern-based qualitative
  analytic approaches}.
\newblock \bibinfo{journal}{\emph{Counselling and psychotherapy research}}
  \bibinfo{volume}{21}, \bibinfo{number}{1} (\bibinfo{year}{2021}),
  \bibinfo{pages}{37--47}.
\newblock


\bibitem[Braun and Clarke(2021b)]%
        {braun2021thematic}
\bibfield{author}{\bibinfo{person}{Virginia Braun} {and}
  \bibinfo{person}{Victoria Clarke}.} \bibinfo{year}{2021}\natexlab{b}.
\newblock \showarticletitle{Thematic analysis: A practical guide}.
\newblock  (\bibinfo{year}{2021}).
\newblock


\bibitem[Braun and Clarke(2022a)]%
        {braun2022childfree}
\bibfield{author}{\bibinfo{person}{Virginia Braun} {and}
  \bibinfo{person}{Victoria Clarke}.} \bibinfo{year}{2022}\natexlab{a}.
\newblock \bibinfo{title}{'Childfree' dataset}.
\newblock \bibinfo{howpublished}{Companion website for \emph{Thematic Analysis:
  A Practical Guide}, Sage}.
\newblock
\urldef\tempurl%
\url{https://study.sagepub.com/thematicanalysis/student-resources/chapter-3/datasets}
\showURL{%
\tempurl}


\bibitem[Braun and Clarke(2022b)]%
        {braun2022menhealthyeating}
\bibfield{author}{\bibinfo{person}{Virginia Braun} {and}
  \bibinfo{person}{Victoria Clarke}.} \bibinfo{year}{2022}\natexlab{b}.
\newblock \bibinfo{title}{'Men and healthy eating' dataset}.
\newblock \bibinfo{howpublished}{Companion website for \emph{Thematic Analysis:
  A Practical Guide}, Sage}.
\newblock
\urldef\tempurl%
\url{https://study.sagepub.com/thematicanalysis/resource-map}
\showURL{%
\tempurl}
\newblock
\shownote{Compilation of four publicly available online articles. Accessed 31
  August 2026}.


\bibitem[Brysbaert(2019)]%
        {BRYSBAERT2019104047}
\bibfield{author}{\bibinfo{person}{Marc Brysbaert}.}
  \bibinfo{year}{2019}\natexlab{}.
\newblock \showarticletitle{How many words do we read per minute? A review and
  meta-analysis of reading rate}.
\newblock \bibinfo{journal}{\emph{Journal of Memory and Language}}
  \bibinfo{volume}{109} (\bibinfo{year}{2019}), \bibinfo{pages}{104047}.
\newblock
\showISSN{0749-596X}
\href{https://doi.org/10.1016/j.jml.2019.104047}{doi:\nolinkurl{10.1016/j.jml.2019.104047}}


\bibitem[Bu{\c{c}}inca et~al\mbox{.}(2021)]%
        {buccinca2021trust}
\bibfield{author}{\bibinfo{person}{Zana Bu{\c{c}}inca},
  \bibinfo{person}{Maja~Barbara Malaya}, {and} \bibinfo{person}{Krzysztof~Z
  Gajos}.} \bibinfo{year}{2021}\natexlab{}.
\newblock \showarticletitle{To trust or to think: cognitive forcing functions
  can reduce overreliance on AI in AI-assisted decision-making}.
\newblock \bibinfo{journal}{\emph{Proceedings of the ACM on Human-computer
  Interaction}} \bibinfo{volume}{5}, \bibinfo{number}{CSCW1}
  (\bibinfo{year}{2021}), \bibinfo{pages}{1--21}.
\newblock


\bibitem[Buston(1997)]%
        {buston1997qualdebatescomputers}
\bibfield{author}{\bibinfo{person}{K. Buston}.}
  \bibinfo{year}{1997}\natexlab{}.
\newblock \showarticletitle{NUD*IST in Action: Its use and its Usefulness in a
  Study of Chronic Illness in Young People}.
\newblock \bibinfo{journal}{\emph{Sociological Research Online}}
  \bibinfo{volume}{2}, \bibinfo{number}{3} (\bibinfo{year}{1997}),
  \bibinfo{pages}{39--51}.
\newblock
\showeprint{https://doi.org/10.5153/sro.89}
\href{https://doi.org/10.5153/sro.89}{doi:\nolinkurl{10.5153/sro.89}}


\bibitem[Charmaz(2006)]%
        {charmaz2006constructing}
\bibfield{author}{\bibinfo{person}{Kathy Charmaz}.}
  \bibinfo{year}{2006}\natexlab{}.
\newblock \bibinfo{booktitle}{\emph{Constructing grounded theory: A practical
  guide through qualitative analysis}}.
\newblock \bibinfo{publisher}{Sage}.
\newblock


\bibitem[Chen et~al\mbox{.}(2026)]%
        {chen2026computational}
\bibfield{author}{\bibinfo{person}{John Chen},
  \bibinfo{person}{Alexandros~Nikolaos Lotsos}, \bibinfo{person}{Sihan Cheng},
  \bibinfo{person}{Lexie Zhao}, \bibinfo{person}{Yanjia Zhang},
  \bibinfo{person}{Jessica Hullman}, \bibinfo{person}{Bruce Sherin},
  \bibinfo{person}{Uri Wilensky}, {and} \bibinfo{person}{Michael Horn}.}
  \bibinfo{year}{2026}\natexlab{}.
\newblock \showarticletitle{A Computational Method for Measuring Open Codes in
  Qualitative Analysis}. In \bibinfo{booktitle}{\emph{Findings of the
  Association for Computational Linguistics: ACL 2026}}.
  \bibinfo{pages}{41740--41758}.
\newblock


\bibitem[Chinchor and Sundheim(1993)]%
        {chinchor1993muc5}
\bibfield{author}{\bibinfo{person}{Nancy Chinchor} {and}
  \bibinfo{person}{Beth~M. Sundheim}.} \bibinfo{year}{1993}\natexlab{}.
\newblock \showarticletitle{MUC-5 evaluation metrics}. In
  \bibinfo{booktitle}{\emph{Fifth Message Understanding Conference (MUC-5):
  Proceedings of a Conference Held in Baltimore, Maryland, August 25-27,
  1993}}.
\newblock


\bibitem[De~Paoli(2024)]%
        {de2024performing}
\bibfield{author}{\bibinfo{person}{Stefano De~Paoli}.}
  \bibinfo{year}{2024}\natexlab{}.
\newblock \showarticletitle{Performing an inductive thematic analysis of
  semi-structured interviews with a large language model: An exploration and
  provocation on the limits of the approach}.
\newblock \bibinfo{journal}{\emph{Social Science Computer Review}}
  \bibinfo{volume}{42}, \bibinfo{number}{4} (\bibinfo{year}{2024}),
  \bibinfo{pages}{997--1019}.
\newblock


\bibitem[De~Paoli(2026a)]%
        {de2026can}
\bibfield{author}{\bibinfo{person}{Stefano De~Paoli}.}
  \bibinfo{year}{2026}\natexlab{a}.
\newblock \showarticletitle{Can machines perform a qualitative data analysis?
  Reading the debate with Alan Turing}.
\newblock \bibinfo{journal}{\emph{Social Science Computer Review}}
  (\bibinfo{year}{2026}), \bibinfo{pages}{08944393261451707}.
\newblock


\bibitem[De~Paoli(2026b)]%
        {de2026we}
\bibfield{author}{\bibinfo{person}{Stefano De~Paoli}.}
  \bibinfo{year}{2026}\natexlab{b}.
\newblock \showarticletitle{Why we should reject to reject the use of
  generative artificial intelligence in qualitative analysis: A response to
  Jowsey, Braun, Clarke, Lupton, and Fine (2025)}.
\newblock \bibinfo{journal}{\emph{Qualitative Inquiry}} (\bibinfo{year}{2026}),
  \bibinfo{pages}{10778004261425137}.
\newblock


\bibitem[Deiner et~al\mbox{.}(2024)]%
        {deiner2024large}
\bibfield{author}{\bibinfo{person}{Michael~S Deiner}, \bibinfo{person}{Vlad
  Honcharov}, \bibinfo{person}{Jiawei Li}, \bibinfo{person}{Tim~K Mackey},
  \bibinfo{person}{Travis~C Porco}, {and} \bibinfo{person}{Urmimala Sarkar}.}
  \bibinfo{year}{2024}\natexlab{}.
\newblock \showarticletitle{Large language models can enable inductive thematic
  analysis of a social media corpus in a single prompt: human validation
  study}.
\newblock \bibinfo{journal}{\emph{JMIR infodemiology}} \bibinfo{volume}{4},
  \bibinfo{number}{1} (\bibinfo{year}{2024}), \bibinfo{pages}{e59641}.
\newblock


\bibitem[Draxler et~al\mbox{.}(2024)]%
        {draxler2024ai}
\bibfield{author}{\bibinfo{person}{Fiona Draxler}, \bibinfo{person}{Anna
  Werner}, \bibinfo{person}{Florian Lehmann}, \bibinfo{person}{Matthias Hoppe},
  \bibinfo{person}{Albrecht Schmidt}, \bibinfo{person}{Daniel Buschek}, {and}
  \bibinfo{person}{Robin Welsch}.} \bibinfo{year}{2024}\natexlab{}.
\newblock \showarticletitle{The AI ghostwriter effect: When users do not
  perceive ownership of AI-generated text but self-declare as authors}.
\newblock \bibinfo{journal}{\emph{ACM Transactions on Computer-Human
  Interaction}} \bibinfo{volume}{31}, \bibinfo{number}{2}
  (\bibinfo{year}{2024}), \bibinfo{pages}{1--40}.
\newblock


\bibitem[Flanders et~al\mbox{.}(2025)]%
        {flanders2025ai}
\bibfield{author}{\bibinfo{person}{Samuel Flanders}, \bibinfo{person}{Melati
  Nungsari}, {and} \bibinfo{person}{Mark Cheong~Wing Loong}.}
  \bibinfo{year}{2025}\natexlab{}.
\newblock \showarticletitle{AI coding with few-shot prompting for thematic
  analysis}.
\newblock \bibinfo{journal}{\emph{arXiv preprint arXiv:2504.07408}}
  (\bibinfo{year}{2025}).
\newblock


\bibitem[Friese(2026)]%
        {friese2026coding}
\bibfield{author}{\bibinfo{person}{Susanne Friese}.}
  \bibinfo{year}{2026}\natexlab{}.
\newblock \showarticletitle{From coding to conversation: A new methodological
  framework for AI-assisted qualitative analysis}.
\newblock \bibinfo{journal}{\emph{Qualitative Inquiry}} (\bibinfo{year}{2026}),
  \bibinfo{pages}{10778004251412871}.
\newblock


\bibitem[Friese et~al\mbox{.}(2026)]%
        {friese2026beyondbinary}
\bibfield{author}{\bibinfo{person}{Susanne Friese}, \bibinfo{person}{Kien
  Nguyen-Trung}, \bibinfo{person}{Steve Powell}, {and}
  \bibinfo{person}{David~L. Morgan}.} \bibinfo{year}{2026}\natexlab{}.
\newblock \showarticletitle{Beyond Binary Positions: Making Space for Critical
  and Reflexive GenAI Integration in Qualitative Research}.
\newblock \bibinfo{journal}{\emph{Qualitative Inquiry}} \bibinfo{volume}{0},
  \bibinfo{number}{0} (\bibinfo{year}{2026}),
  \bibinfo{pages}{10778004261429393}.
\newblock
\showeprint{https://doi.org/10.1177/10778004261429393}
\href{https://doi.org/10.1177/10778004261429393}{doi:\nolinkurl{10.1177/10778004261429393}}


\bibitem[Gajos and Mamykina(2022)]%
        {gajos2022people}
\bibfield{author}{\bibinfo{person}{Krzysztof~Z Gajos} {and}
  \bibinfo{person}{Lena Mamykina}.} \bibinfo{year}{2022}\natexlab{}.
\newblock \showarticletitle{Do people engage cognitively with AI? Impact of AI
  assistance on incidental learning}. In \bibinfo{booktitle}{\emph{Proceedings
  of the 27th International Conference on Intelligent User Interfaces}}.
  \bibinfo{pages}{794--806}.
\newblock


\bibitem[Gao et~al\mbox{.}(2024)]%
        {gao2024collabcoder}
\bibfield{author}{\bibinfo{person}{Jie Gao}, \bibinfo{person}{Yuchen Guo},
  \bibinfo{person}{Gionnieve Lim}, \bibinfo{person}{Tianqin Zhang},
  \bibinfo{person}{Zheng Zhang}, \bibinfo{person}{Toby Jia-Jun Li}, {and}
  \bibinfo{person}{Simon~Tangi Perrault}.} \bibinfo{year}{2024}\natexlab{}.
\newblock \showarticletitle{CollabCoder: A Lower-barrier, Rigorous Workflow for
  Inductive Collaborative Qualitative Analysis with Large Language Models}. In
  \bibinfo{booktitle}{\emph{Proceedings of the 2024 CHI Conference on Human
  Factors in Computing Systems}} (Honolulu, HI, USA)
  \emph{(\bibinfo{series}{CHI '24})}. \bibinfo{publisher}{Association for
  Computing Machinery}, \bibinfo{address}{New York, NY, USA}, Article
  \bibinfo{articleno}{11}, \bibinfo{numpages}{29}~pages.
\newblock
\showISBNx{9798400703300}
\href{https://doi.org/10.1145/3613904.3642002}{doi:\nolinkurl{10.1145/3613904.3642002}}


\bibitem[Goyanes et~al\mbox{.}(2025)]%
        {goyanes2025thematic}
\bibfield{author}{\bibinfo{person}{Manuel Goyanes}, \bibinfo{person}{Carlos
  Lopezosa}, {and} \bibinfo{person}{Beatriz Jord{\'a}}.}
  \bibinfo{year}{2025}\natexlab{}.
\newblock \showarticletitle{Thematic analysis of interview data with ChatGPT:
  Designing and testing a reliable research protocol for qualitative research}.
\newblock \bibinfo{journal}{\emph{Quality \& Quantity}} \bibinfo{volume}{59},
  \bibinfo{number}{6} (\bibinfo{year}{2025}), \bibinfo{pages}{5491--5510}.
\newblock


\bibitem[Greenhalgh(2026)]%
        {greenhalgh2026}
\bibfield{author}{\bibinfo{person}{Trisha Greenhalgh}.}
  \bibinfo{year}{2026}\natexlab{}.
\newblock \showarticletitle{Reflexive Qualitative Research and Generative AI: A
  Call to go Beyond the Binary}.
\newblock \bibinfo{journal}{\emph{Qualitative Inquiry}} \bibinfo{volume}{0},
  \bibinfo{number}{0} (\bibinfo{year}{2026}),
  \bibinfo{pages}{10778004261429383}.
\newblock
\showeprint{https://doi.org/10.1177/10778004261429383}
\href{https://doi.org/10.1177/10778004261429383}{doi:\nolinkurl{10.1177/10778004261429383}}


\bibitem[Gupta et~al\mbox{.}(2026)]%
        {gupta2026genAIinqualresearch}
\bibfield{author}{\bibinfo{person}{Pallavi Gupta}, \bibinfo{person}{Maxim
  Topaz}, \bibinfo{person}{Kathryn~A. Connell}, \bibinfo{person}{Hyunmin Yu},
  {and} \bibinfo{person}{Laura-Maria Peltonen}.}
  \bibinfo{year}{2026}\natexlab{}.
\newblock \showarticletitle{Generative AI in Qualitative Health Research: What
  the Emerging Evidence Shows}.
\newblock \bibinfo{journal}{\emph{Nursing Inquiry}} \bibinfo{volume}{33},
  \bibinfo{number}{3} (\bibinfo{year}{2026}), \bibinfo{pages}{e70140}.
\newblock
\showeprint{https://onlinelibrary.wiley.com/doi/pdf/10.1111/nin.70140}
\href{https://doi.org/10.1111/nin.70140}{doi:\nolinkurl{10.1111/nin.70140}}


\bibitem[Hempel et~al\mbox{.}(2019)]%
        {sketchnsketch}
\bibfield{author}{\bibinfo{person}{Brian Hempel}, \bibinfo{person}{Justin
  Lubin}, {and} \bibinfo{person}{Ravi Chugh}.} \bibinfo{year}{2019}\natexlab{}.
\newblock \showarticletitle{Sketch-n-sketch: Output-directed programming for
  svg}. In \bibinfo{booktitle}{\emph{Proceedings of the 32nd Annual ACM
  Symposium on User Interface Software and Technology}}.
  \bibinfo{pages}{281--292}.
\newblock


\bibitem[Hollan et~al\mbox{.}(2000)]%
        {hollan2000distributed}
\bibfield{author}{\bibinfo{person}{James Hollan}, \bibinfo{person}{Edwin
  Hutchins}, {and} \bibinfo{person}{David Kirsh}.}
  \bibinfo{year}{2000}\natexlab{}.
\newblock \showarticletitle{Distributed cognition: toward a new foundation for
  human-computer interaction research}.
\newblock \bibinfo{journal}{\emph{ACM Transactions on Computer-Human
  Interaction (TOCHI)}} \bibinfo{volume}{7}, \bibinfo{number}{2}
  (\bibinfo{year}{2000}), \bibinfo{pages}{174--196}.
\newblock


\bibitem[Iba et~al\mbox{.}(2017)]%
        {iba2017kj}
\bibfield{author}{\bibinfo{person}{Takashi Iba}, \bibinfo{person}{Ayaka
  Yoshikawa}, {and} \bibinfo{person}{Konomi Munakata}.}
  \bibinfo{year}{2017}\natexlab{}.
\newblock \showarticletitle{Philosophy and methodology of clustering in pattern
  mining: Japanese anthropologist Jiro Kawakita's KJ method}. In
  \bibinfo{booktitle}{\emph{Proceedings of the 24th Conference on Pattern
  Languages of Programs}} (Vancouver, British Columbia, Canada)
  \emph{(\bibinfo{series}{PLoP '17})}. \bibinfo{publisher}{The Hillside Group},
  \bibinfo{address}{USA}, Article \bibinfo{articleno}{12},
  \bibinfo{numpages}{11}~pages.
\newblock
\showISBNx{9781941652060}


\bibitem[Jowsey et~al\mbox{.}(2025a)]%
        {werejectuseaiqual}
\bibfield{author}{\bibinfo{person}{Tanisha Jowsey}, \bibinfo{person}{Virginia
  Braun}, \bibinfo{person}{Victoria Clarke}, \bibinfo{person}{Deborah Lupton},
  {and} \bibinfo{person}{Michelle Fine}.} \bibinfo{year}{2025}\natexlab{a}.
\newblock \showarticletitle{We Reject the Use of Generative Artificial
  Intelligence for Reflexive Qualitative Research}.
\newblock \bibinfo{journal}{\emph{Qualitative Inquiry}} \bibinfo{volume}{0},
  \bibinfo{number}{0} (\bibinfo{year}{2025}),
  \bibinfo{pages}{10778004251401851}.
\newblock
\showeprint{https://doi.org/10.1177/10778004251401851}
\href{https://doi.org/10.1177/10778004251401851}{doi:\nolinkurl{10.1177/10778004251401851}}


\bibitem[Jowsey et~al\mbox{.}(2025b)]%
        {jowsey2025frankenstein}
\bibfield{author}{\bibinfo{person}{Tanisha Jowsey}, \bibinfo{person}{Peta
  Stapleton}, \bibinfo{person}{Shawna Campbell}, \bibinfo{person}{Alexandra
  Davidson}, \bibinfo{person}{Cher McGillivray}, \bibinfo{person}{Isabella
  Maugeri}, \bibinfo{person}{Megan Lee}, {and} \bibinfo{person}{Justin Keogh}.}
  \bibinfo{year}{2025}\natexlab{b}.
\newblock \showarticletitle{Frankenstein, thematic analysis and generative
  artificial intelligence: Quality appraisal methods and considerations for
  qualitative research}.
\newblock \bibinfo{journal}{\emph{PloS one}} \bibinfo{volume}{20},
  \bibinfo{number}{9} (\bibinfo{year}{2025}), \bibinfo{pages}{e0330217}.
\newblock


\bibitem[Katz et~al\mbox{.}(2026)]%
        {katz2026thematic}
\bibfield{author}{\bibinfo{person}{Andrew Katz},
  \bibinfo{person}{Gabriella~Coloyan Fleming}, {and} \bibinfo{person}{Joyce~B
  Main}.} \bibinfo{year}{2026}\natexlab{}.
\newblock \showarticletitle{Thematic analysis with open-source generative AI
  and machine learning: A new method for inductive qualitative codebook
  development}.
\newblock \bibinfo{journal}{\emph{Humanities and Social Sciences
  Communications}} \bibinfo{volume}{13}, \bibinfo{number}{1}
  (\bibinfo{year}{2026}), \bibinfo{pages}{209}.
\newblock


\bibitem[Kawakita(1973)]%
        {kawakita1973kj}
\bibfield{author}{\bibinfo{person}{Jiro Kawakita}.}
  \bibinfo{year}{1973}\natexlab{}.
\newblock \showarticletitle{The KJ Method and the Dream of Enlightening
  Regional Geography}.
\newblock \bibinfo{journal}{\emph{Human Geography}} \bibinfo{volume}{25},
  \bibinfo{number}{5} (\bibinfo{year}{1973}), \bibinfo{pages}{493--522}.
\newblock
\newblock
\shownote{Translated from the original Japanese}.


\bibitem[Kosmyna et~al\mbox{.}(2025)]%
        {kosmyna2025your}
\bibfield{author}{\bibinfo{person}{Nataliya Kosmyna}, \bibinfo{person}{Eugene
  Hauptmann}, \bibinfo{person}{Ye~Tong Yuan}, \bibinfo{person}{Jessica Situ},
  \bibinfo{person}{Xian-Hao Liao}, \bibinfo{person}{Ashly~Vivian Beresnitzky},
  \bibinfo{person}{Iris Braunstein}, {and} \bibinfo{person}{Pattie Maes}.}
  \bibinfo{year}{2025}\natexlab{}.
\newblock \showarticletitle{Your brain on ChatGPT: Accumulation of cognitive
  debt when using an AI assistant for essay writing task}.
\newblock \bibinfo{journal}{\emph{arXiv preprint arXiv:2506.08872}}
  \bibinfo{volume}{4} (\bibinfo{year}{2025}), \bibinfo{pages}{206}.
\newblock


\bibitem[Lenth and Piaskowski(2026)]%
        {emmeans}
\bibfield{author}{\bibinfo{person}{Russell~V. Lenth} {and}
  \bibinfo{person}{Julia Piaskowski}.} \bibinfo{year}{2026}\natexlab{}.
\newblock \bibinfo{booktitle}{\emph{emmeans: Estimated Marginal Means, aka
  Least-Squares Means}}.
\newblock
\urldef\tempurl%
\url{https://rvlenth.github.io/emmeans/}
\showURL{%
\tempurl}
\newblock
\shownote{R package version 2.0.5}.


\bibitem[Li et~al\mbox{.}(2023)]%
        {li2023beyond}
\bibfield{author}{\bibinfo{person}{Jingyi Li}, \bibinfo{person}{Eric Rawn},
  \bibinfo{person}{Jacob Ritchie}, \bibinfo{person}{Jasper Tran~O'Leary}, {and}
  \bibinfo{person}{Sean Follmer}.} \bibinfo{year}{2023}\natexlab{}.
\newblock \showarticletitle{Beyond the Artifact: Power as a Lens for Creativity
  Support Tools}. In \bibinfo{booktitle}{\emph{Proceedings of the 36th Annual
  ACM Symposium on User Interface Software and Technology}} (San Francisco, CA,
  USA) \emph{(\bibinfo{series}{UIST '23})}. \bibinfo{publisher}{Association for
  Computing Machinery}, \bibinfo{address}{New York, NY, USA}, Article
  \bibinfo{articleno}{47}, \bibinfo{numpages}{15}~pages.
\newblock
\showISBNx{9798400701320}
\href{https://doi.org/10.1145/3586183.3606831}{doi:\nolinkurl{10.1145/3586183.3606831}}


\bibitem[Lins~de Holanda~Coelho et~al\mbox{.}(2020)]%
        {lins2020very}
\bibfield{author}{\bibinfo{person}{Gabriel Lins~de Holanda~Coelho},
  \bibinfo{person}{Paul HP~Hanel}, {and} \bibinfo{person}{Lukas J.~Wolf}.}
  \bibinfo{year}{2020}\natexlab{}.
\newblock \showarticletitle{The very efficient assessment of need for
  cognition: Developing a six-item version}.
\newblock \bibinfo{journal}{\emph{Assessment}} \bibinfo{volume}{27},
  \bibinfo{number}{8} (\bibinfo{year}{2020}), \bibinfo{pages}{1870--1885}.
\newblock


\bibitem[Lu et~al\mbox{.}(2017)]%
        {LU201763}
\bibfield{author}{\bibinfo{person}{Jackson~G. Lu}, \bibinfo{person}{Modupe
  Akinola}, {and} \bibinfo{person}{Malia~F. Mason}.}
  \bibinfo{year}{2017}\natexlab{}.
\newblock \showarticletitle{“Switching On” creativity: Task switching can
  increase creativity by reducing cognitive fixation}.
\newblock \bibinfo{journal}{\emph{Organizational Behavior and Human Decision
  Processes}}  \bibinfo{volume}{139} (\bibinfo{year}{2017}),
  \bibinfo{pages}{63--75}.
\newblock
\showISSN{0749-5978}
\href{https://doi.org/10.1016/j.obhdp.2017.01.005}{doi:\nolinkurl{10.1016/j.obhdp.2017.01.005}}


\bibitem[Ma et~al\mbox{.}(2025)]%
        {ma2025garden}
\bibfield{author}{\bibinfo{person}{Donghyeok Ma}, \bibinfo{person}{Hanbee
  Jang}, \bibinfo{person}{Joon~Hyub Lee}, {and} \bibinfo{person}{Seok-Hyung
  Bae}.} \bibinfo{year}{2025}\natexlab{}.
\newblock \showarticletitle{Garden of Papers: Finding, Reading, and Organizing
  Research Papers in a Visual, Integrated, and Flexible Workspace}. In
  \bibinfo{booktitle}{\emph{Proceedings of the 38th Annual ACM Symposium on
  User Interface Software and Technology}}. \bibinfo{pages}{1--15}.
\newblock


\bibitem[Mainemelis et~al\mbox{.}(2015)]%
        {mainemelis2015creative}
\bibfield{author}{\bibinfo{person}{Charalampos Mainemelis},
  \bibinfo{person}{Ronit Kark}, {and} \bibinfo{person}{Olga Epitropaki}.}
  \bibinfo{year}{2015}\natexlab{}.
\newblock \showarticletitle{Creative leadership: A multi-context
  conceptualization}.
\newblock \bibinfo{journal}{\emph{Academy of Management Annals}}
  \bibinfo{volume}{9}, \bibinfo{number}{1} (\bibinfo{year}{2015}),
  \bibinfo{pages}{393--482}.
\newblock


\bibitem[Marathe and Toyama(2018)]%
        {marathe2018codingqualitative}
\bibfield{author}{\bibinfo{person}{Megh Marathe} {and} \bibinfo{person}{Kentaro
  Toyama}.} \bibinfo{year}{2018}\natexlab{}.
\newblock \showarticletitle{Semi-Automated Coding for Qualitative Research: A
  User-Centered Inquiry and Initial Prototypes}. In
  \bibinfo{booktitle}{\emph{Proceedings of the 2018 CHI Conference on Human
  Factors in Computing Systems}} (Montreal QC, Canada)
  \emph{(\bibinfo{series}{CHI '18})}. \bibinfo{publisher}{Association for
  Computing Machinery}, \bibinfo{address}{New York, NY, USA},
  \bibinfo{pages}{1–12}.
\newblock
\showISBNx{9781450356206}
\href{https://doi.org/10.1145/3173574.3173922}{doi:\nolinkurl{10.1145/3173574.3173922}}


\bibitem[Mendoza and Quilantang(2026)]%
        {mendoza2026inrelation}
\bibfield{author}{\bibinfo{person}{Karl Patrick~R. Mendoza} {and}
  \bibinfo{person}{Rae~Francis Quilantang}.} \bibinfo{year}{2026}\natexlab{}.
\newblock \showarticletitle{In relation, not replacement: a reflexive case for
  generative AI in qualitative research}.
\newblock \bibinfo{journal}{\emph{Qualitative Research Journal}}
  (\bibinfo{date}{05} \bibinfo{year}{2026}), \bibinfo{pages}{1--12}.
\newblock
\showISSN{1443-9883}
\showeprint{https://www.emerald.com/qrj/article-pdf/doi/10.1108/QRJ-11-2025-0428/11581033/qrj-11-2025-0428en.pdf}
\href{https://doi.org/10.1108/QRJ-11-2025-0428}{doi:\nolinkurl{10.1108/QRJ-11-2025-0428}}


\bibitem[Neustaedter and Sengers(2012)]%
        {sengers2012autobiographical}
\bibfield{author}{\bibinfo{person}{Carman Neustaedter} {and}
  \bibinfo{person}{Phoebe Sengers}.} \bibinfo{year}{2012}\natexlab{}.
\newblock \showarticletitle{Autobiographical design in HCI research: designing
  and learning through use-it-yourself}. In
  \bibinfo{booktitle}{\emph{Proceedings of the Designing Interactive Systems
  Conference}} (Newcastle Upon Tyne, United Kingdom)
  \emph{(\bibinfo{series}{DIS '12})}. \bibinfo{publisher}{Association for
  Computing Machinery}, \bibinfo{address}{New York, NY, USA},
  \bibinfo{pages}{514–523}.
\newblock
\showISBNx{9781450312103}
\href{https://doi.org/10.1145/2317956.2318034}{doi:\nolinkurl{10.1145/2317956.2318034}}


\bibitem[Nguyen-Trung et~al\mbox{.}(2026)]%
        {nguyen2026navigating}
\bibfield{author}{\bibinfo{person}{Kien Nguyen-Trung},
  \bibinfo{person}{Ha~Kyung~Hidy Kong}, {and} \bibinfo{person}{Shinya Uekusa}.}
  \bibinfo{year}{2026}\natexlab{}.
\newblock \showarticletitle{Navigating the recent debates on generative AI in
  (reflexive) qualitative research: Mapping a fast-evolving field}.
\newblock  (\bibinfo{year}{2026}).
\newblock


\bibitem[Pi et~al\mbox{.}(2026)]%
        {pi2026bridging}
\bibfield{author}{\bibinfo{person}{Xinyu Pi}, \bibinfo{person}{Qisen Yang},
  \bibinfo{person}{Chuong Nguyen}, {and} \bibinfo{person}{Hua Shen}.}
  \bibinfo{year}{2026}\natexlab{}.
\newblock \showarticletitle{Bridging Human Interpretation and Machine
  Representation: A Landscape of Qualitative Data Analysis in the LLM Era}.
\newblock \bibinfo{journal}{\emph{arXiv preprint arXiv:2601.11739}}
  (\bibinfo{year}{2026}).
\newblock


\bibitem[Puranik et~al\mbox{.}(2025)]%
        {puranik2025not}
\bibfield{author}{\bibinfo{person}{Anoushka Puranik}, \bibinfo{person}{Ester
  Chen}, \bibinfo{person}{Roshan~L Peiris}, {and} \bibinfo{person}{Hidy Kong}.}
  \bibinfo{year}{2025}\natexlab{}.
\newblock \showarticletitle{Not a Collaborator or a Supervisor, but an
  Assistant: Striking the Balance Between Efficiency and Ownership in
  AI-incorporated Qualitative Data Analysis}.
\newblock \bibinfo{journal}{\emph{arXiv preprint arXiv:2509.18297}}
  (\bibinfo{year}{2025}).
\newblock


\bibitem[Rigby and Iacovides(2026)]%
        {rigby2026reflexivethematicanalysishci}
\bibfield{author}{\bibinfo{person}{Jacob~M Rigby} {and} \bibinfo{person}{Ioanna
  Iacovides}.} \bibinfo{year}{2026}\natexlab{}.
\newblock \showarticletitle{Towards Better Reflexive Thematic Analysis in HCI:
  A Scoping Review of Practice at CHI}. In
  \bibinfo{booktitle}{\emph{Proceedings of the 2026 CHI Conference on Human
  Factors in Computing Systems}} \emph{(\bibinfo{series}{CHI '26})}.
  \bibinfo{publisher}{Association for Computing Machinery},
  \bibinfo{address}{New York, NY, USA}, Article \bibinfo{articleno}{1235},
  \bibinfo{numpages}{18}~pages.
\newblock
\showISBNx{9798400722783}
\href{https://doi.org/10.1145/3772318.3790417}{doi:\nolinkurl{10.1145/3772318.3790417}}


\bibitem[Rogers(1954)]%
        {rogers1954toward}
\bibfield{author}{\bibinfo{person}{Carl~R Rogers}.}
  \bibinfo{year}{1954}\natexlab{}.
\newblock \showarticletitle{Toward a theory of creativity}.
\newblock \bibinfo{journal}{\emph{ETC: A review of general semantics}}
  (\bibinfo{year}{1954}), \bibinfo{pages}{249--260}.
\newblock


\bibitem[Schmitt et~al\mbox{.}({[n.\,d.]})]%
        {SchmittGTT}
\bibfield{author}{\bibinfo{person}{Bernd Schmitt}, \bibinfo{person}{Shuyi Hao},
  \bibinfo{person}{Michel~Tuan Pham}, {and} \bibinfo{person}{Reto Hofstetter}.}
  \bibinfo{year}{[n.\,d.]}\natexlab{}.
\newblock \showarticletitle{Generative grounded theory (GGT): Inductive theory
  building in the age of generative AI}.
\newblock \bibinfo{journal}{\emph{Journal of Consumer Psychology}}
  \bibinfo{volume}{n/a}, \bibinfo{number}{n/a} (\bibinfo{year}{[n.\,d.]}).
\newblock
\showeprint{https://myscp.onlinelibrary.wiley.com/doi/pdf/10.1002/jcpy.70036}
\href{https://doi.org/10.1002/jcpy.70036}{doi:\nolinkurl{10.1002/jcpy.70036}}


\bibitem[Schroeder et~al\mbox{.}(2025)]%
        {schroeder2025llmsqualresearch}
\bibfield{author}{\bibinfo{person}{Hope Schroeder}, \bibinfo{person}{Marianne
  Aubin Le~Qu{\'e}r{\'e}}, \bibinfo{person}{Casey Randazzo},
  \bibinfo{person}{David Mimno}, {and} \bibinfo{person}{Sarita Schoenebeck}.}
  \bibinfo{year}{2025}\natexlab{}.
\newblock \showarticletitle{Large Language Models in Qualitative Research:
  Uses, Tensions, and Intentions}. In \bibinfo{booktitle}{\emph{Proceedings of
  the 2025 CHI Conference on Human Factors in Computing Systems}}
  \emph{(\bibinfo{series}{CHI '25})}. \bibinfo{publisher}{Association for
  Computing Machinery}, \bibinfo{address}{New York, NY, USA}, Article
  \bibinfo{articleno}{481}, \bibinfo{numpages}{17}~pages.
\newblock
\showISBNx{9798400713941}
\href{https://doi.org/10.1145/3706598.3713120}{doi:\nolinkurl{10.1145/3706598.3713120}}


\bibitem[Scupin(1997)]%
        {scupin1997kj}
\bibfield{author}{\bibinfo{person}{Raymond Scupin}.}
  \bibinfo{year}{1997}\natexlab{}.
\newblock \showarticletitle{The KJ method: A technique for analyzing data
  derived from Japanese ethnology}.
\newblock \bibinfo{journal}{\emph{Human organization}} \bibinfo{volume}{56},
  \bibinfo{number}{2} (\bibinfo{year}{1997}), \bibinfo{pages}{233--237}.
\newblock


\bibitem[Sharma and Wallace(2025)]%
        {sharma2025details}
\bibfield{author}{\bibinfo{person}{Ansh Sharma} {and} \bibinfo{person}{James~R
  Wallace}.} \bibinfo{year}{2025}\natexlab{}.
\newblock \showarticletitle{DeTAILS: Deep thematic analysis with iterative LLM
  support}. In \bibinfo{booktitle}{\emph{Proceedings of the 7th ACM Conference
  on Conversational User Interfaces}}. \bibinfo{pages}{1--7}.
\newblock


\bibitem[Suh et~al\mbox{.}(2023)]%
        {suh2023sensecape}
\bibfield{author}{\bibinfo{person}{Sangho Suh}, \bibinfo{person}{Bryan Min},
  \bibinfo{person}{Srishti Palani}, {and} \bibinfo{person}{Haijun Xia}.}
  \bibinfo{year}{2023}\natexlab{}.
\newblock \showarticletitle{Sensecape: Enabling multilevel exploration and
  sensemaking with large language models}. In
  \bibinfo{booktitle}{\emph{Proceedings of the 36th annual ACM symposium on
  user interface software and technology}}. \bibinfo{pages}{1--18}.
\newblock


\bibitem[Tapal et~al\mbox{.}(2017)]%
        {tapal2017sense}
\bibfield{author}{\bibinfo{person}{Adam Tapal}, \bibinfo{person}{Ela Oren},
  \bibinfo{person}{Reuven Dar}, {and} \bibinfo{person}{Baruch Eitam}.}
  \bibinfo{year}{2017}\natexlab{}.
\newblock \showarticletitle{The sense of agency scale: A measure of consciously
  perceived control over one's mind, body, and the immediate environment}.
\newblock \bibinfo{journal}{\emph{Frontiers in psychology}}
  \bibinfo{volume}{8} (\bibinfo{year}{2017}), \bibinfo{pages}{1552}.
\newblock


\bibitem[Tashman and Edwards(2011)]%
        {tashman2011liquidtext}
\bibfield{author}{\bibinfo{person}{Craig~S Tashman} {and}
  \bibinfo{person}{W~Keith Edwards}.} \bibinfo{year}{2011}\natexlab{}.
\newblock \showarticletitle{LiquidText: a flexible, multitouch environment to
  support active reading}. In \bibinfo{booktitle}{\emph{Proceedings of the
  SIGCHI conference on human factors in computing systems}}.
  \bibinfo{pages}{3285--3294}.
\newblock


\bibitem[Timmermans and Tavory(2026)]%
        {timmermans2026ai}
\bibfield{author}{\bibinfo{person}{Stefan Timmermans} {and}
  \bibinfo{person}{Iddo Tavory}.} \bibinfo{year}{2026}\natexlab{}.
\newblock \bibinfo{title}{AI and Qualitative Data Analysis: On the
  Vulnerability of Thematic Analysis and the Importance of Theorizing}.
\newblock \bibinfo{numpages}{10778004261470128}~pages.
\newblock


\bibitem[Toyama(2011)]%
        {toyama2011technology}
\bibfield{author}{\bibinfo{person}{Kentaro Toyama}.}
  \bibinfo{year}{2011}\natexlab{}.
\newblock \showarticletitle{Technology as amplifier in international
  development}.
\newblock In \bibinfo{booktitle}{\emph{Proceedings of the 2011 iConference}}.
  \bibinfo{pages}{75--82}.
\newblock


\bibitem[Winner(1980)]%
        {winnerdoartifacts}
\bibfield{author}{\bibinfo{person}{Langdon Winner}.}
  \bibinfo{year}{1980}\natexlab{}.
\newblock \showarticletitle{Do Artifacts Have Politics?}
\newblock \bibinfo{journal}{\emph{Daedalus}} \bibinfo{volume}{109},
  \bibinfo{number}{1} (\bibinfo{year}{1980}), \bibinfo{pages}{121--136}.
\newblock
\showISSN{00115266}
\urldef\tempurl%
\url{http://www.jstor.org/stable/20024652}
\showURL{%
\tempurl}


\bibitem[Wu et~al\mbox{.}(2026)]%
        {wu2026squid}
\bibfield{author}{\bibinfo{person}{Yifan Wu}, \bibinfo{person}{Matthew
  Maillet}, \bibinfo{person}{Sebastian Favela}, \bibinfo{person}{Lu{\'\i}za
  Leschziner}, \bibinfo{person}{Lydia~B Chilton}, {and} \bibinfo{person}{Sarah
  Morrison-Smith}.} \bibinfo{year}{2026}\natexlab{}.
\newblock \showarticletitle{SQuID: Investigating Human-AI Collaboration through
  an Interactive Affinity Diagramming Tool}.
\newblock  (\bibinfo{year}{2026}).
\newblock


\bibitem[Ye et~al\mbox{.}(2026)]%
        {ye2026reflexis}
\bibfield{author}{\bibinfo{person}{Runlong Ye}, \bibinfo{person}{Oliver Huang},
  \bibinfo{person}{Patrick Yung Kang~Lee}, \bibinfo{person}{Michael Liut},
  \bibinfo{person}{Carolina Nobre}, {and} \bibinfo{person}{Ha-Kyung Kong}.}
  \bibinfo{year}{2026}\natexlab{}.
\newblock \showarticletitle{Reflexis: Supporting Reflexivity and Rigor in
  Collaborative Qualitative Analysis though Design for Deliberation}. In
  \bibinfo{booktitle}{\emph{Proceedings of the 2026 CHI Conference on Human
  Factors in Computing Systems}} \emph{(\bibinfo{series}{CHI '26})}.
  \bibinfo{publisher}{Association for Computing Machinery},
  \bibinfo{address}{New York, NY, USA}, Article \bibinfo{articleno}{1233},
  \bibinfo{numpages}{31}~pages.
\newblock
\showISBNx{9798400722783}
\href{https://doi.org/10.1145/3772318.3791275}{doi:\nolinkurl{10.1145/3772318.3791275}}


\bibitem[Zhi et~al\mbox{.}(2026)]%
        {zhi2026timeconstraints}
\bibfield{author}{\bibinfo{person}{Jiayin Zhi}, \bibinfo{person}{Harsh Kumar},
  {and} \bibinfo{person}{Mina Lee}.} \bibinfo{year}{2026}\natexlab{}.
\newblock \showarticletitle{Investigating the Effects of LLM Use on Critical
  Thinking Under Time Constraints: Access Timing and Time Availability}. In
  \bibinfo{booktitle}{\emph{Proceedings of the 2026 CHI Conference on Human
  Factors in Computing Systems}} \emph{(\bibinfo{series}{CHI '26})}.
  \bibinfo{publisher}{Association for Computing Machinery},
  \bibinfo{address}{New York, NY, USA}, Article \bibinfo{articleno}{60},
  \bibinfo{numpages}{21}~pages.
\newblock
\showISBNx{9798400722783}
\href{https://doi.org/10.1145/3772318.3791796}{doi:\nolinkurl{10.1145/3772318.3791796}}


\end{thebibliography}

\appendix

\section{Study Materials}
\subsection{Board quality analysis via MUC-5} \label{app:muc5}

Our board analysis uses MUC-5, a named-entity recognition metric in NLP~\cite{chinchor1993muc5}. MUC-5 defines an F1 metric based on five categories of score:~correct, incorrect, partially-correct, missing, or spurious. Given that we ask participants to supply both a theme name and a description in the write-up, we score as follows: a theme is \textit{correct} if it is present on the board and in the write-up, and well described; \textit{incorrect} if it is present in both but incorrectly-described in the write-up (factually wrong); \textit{partially} correct if a board theme is named but it has no description or a too-vague one; \textit{missing} if it is present on the board but not named in the write-up; \textit{spurious} if it is in the write-up, but not on the board. From these counts we calculate $F_1$ score according to the following formulae:

\begin{align*}
    \text{ACTUAL (ACT)} &= \text{COR} + \text{INC} + \text{PAR} + \text{SPU} \\
    \text{POSSIBLE (POS)} &= \text{COR} + \text{INC} + \text{PAR} + \text{MIS} \\
    \text{PRECISION} &= \frac{\text{COR} + 0.5 \times \text{PAR}}{\text{ACT}} \\
    \text{RECALL} &= \frac{\text{COR} + 0.5 \times \text{PAR}}{\text{POS}}
\end{align*}

where $F_1$ is calculated in the usual way:

$$F_1\text{-SCORE} = 2 \times \frac{\text{PRECISION} \times \text{RECALL}}{\text{PRECISION} + \text{RECALL}}$$

\subsection{Semantic diversity analysis algorithm} \label{app:semantic}

For our semantic analysis of participants' final board states, we used the following procedure:

\begin{enumerate}
    \item Generate embeddings representing their final top-level themes: (1) Extract cluster labels from the board data, including their hierarchical structure; (2) embed each cluster and sub-cluster label independently using \texttt{bge-large-en-v1.5}, then mean-pool these vectors to generate one representative embedding for that theme.
    \item For \textit{intra}-participant diversity:~compute the mean pairwise cosine distance among all theme embeddings in each subset of participants in that \textit{condition-dataset pair}. 
    \item For \textit{inter}-participant diversity:~compute a leave-one-out cosine distance from the centroid of one participant to the mean embedding of all other themes from all other participants who experienced that \textit{condition-dataset pair}.
    \item Collapse results from all sessions across datasets (i.e., yielding one result for each condition), making sure to normalize first by the spread of each dataset so the metrics are meaningfully comparable.
\end{enumerate}

To check the robustness of our finding on inter-participant thematic diversity, we also re-analyzed the data using a different embedding model \texttt{mxbai-embed-large-v1}, a version that embedded concatenated themes and their subthemes instead of mean-pooling, and a permutation test instead of leave-one-out; all continued to reach significance for between-subjects diversity, indicating that the effect shown is not the result of one specific algorithm choice.

\section{Supplemental Results}
\begin{figure}[t]
  \centering
  \includegraphics[width=0.5\linewidth]{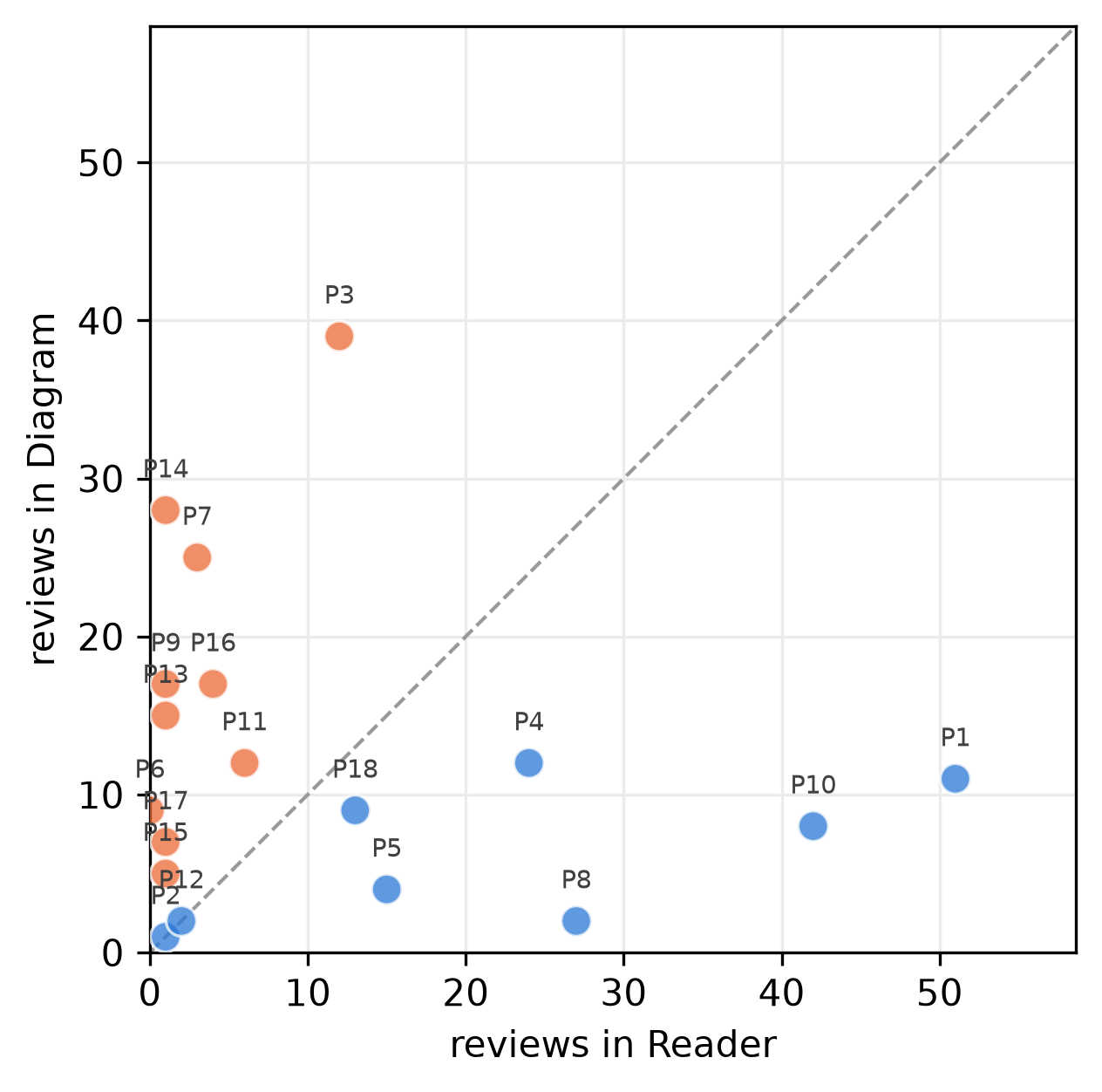}
  \caption{User review strategy by view. The x-axis shows number of suggestion reviews (i.e., accept or reject) of highlights in the Reader view; the y-axis shows reviews of notes in the Diagram view. Participants tend to use one of two suggestion-evaluation strategies, either reviewing suggestions in the context of their surrounding text (i.e., in the Reader; blue dots; n=8) or in the context of other codes and themes (i.e., in the Diagram view; red dots; n=10).}
  \Description{}
  \label{fig:surface-scatter}
  \Description{Scatter plot with one labeled point per participant, plotting suggestion reviews in the Reader (x) against the Diagram (y), with a dashed diagonal marking equal use. Most points lie far from the diagonal, in two groups: one reviewing mostly in the Diagram, the other mostly in the Reader.}
\end{figure}

\paragraph{Suggestions by View} Participants almost universally prefer to work in one surface over another, i.e., the Reader or the Diagram view, when reviewing AI suggestions. Figure~\ref{fig:surface-scatter} shows each participant as a point, with the count of reviewing (i.e., accepting or rejecting) suggestions on the Reader and the Diagram side as the x and y axes respectively. The sample is split; roughly half (n=10) review more in the Diagram.

\section{Study-Specific Exit Survey Items}
\label{app:Exit_scales}

Participants answered the following items after each analysis task. These supplemented the theme-recall task, dataset attention checks, NASA-TLX, SUS, and contextualized Sense of Agency scale~\cite{tapal2017sense,draxler2024ai} described in the study procedure.

\subsection{Ownership, Control, and Leadership}
Following~\citet{draxler2024ai}, participants answered three items on a visual analogue scale anchored by ``Me'' on the left and ``AI'' on the right:
\begin{enumerate}
\item To whom should this analysis belong?
\item Who was in control over the content of this analysis?
\item Who took the lead in analysis?
\end{enumerate}

\subsection{Subjective Experience}
Participants rated six statements on a seven-point scale from \textit{Strongly disagree} to \textit{Strongly agree}:
\begin{enumerate}
\item I could find and organize evidence easily.
\item I felt confident that the themes I produced were well-connected to the source text.
\item I felt confident in the themes I produced.
\item I understood all complexities of the dataset.
\item The tool helped me notice connections I might otherwise have missed.
\item I would use a tool like this in my own qualitative research work.
\end{enumerate}

\section{User Interface Details}
Suggestions act like standard notes and highlights, 
but they are inert, i.e., they cannot interact with other notes on the board, until they are accepted. 

\section{Notes on AI Backend}
To implement \textit{Retrieve}, we used a local model through \textit{Ollama}, \textit{qwen3:30b-a3b-instruct-2507-q4\_K\_M}. During the experiment we used \textit{Claude Sonnet 5} through the OpenRouter API, to ensure that the quality and latency of the AI did not confound the results. \textit{Note Flagging} was implemented with the same technology stack as \textit{Retrieve}. To implement \textit{Focus}, we use text embeddings calculated locally in-browser (\textit{Xenova/bge-small-en-v1.5}).

\end{document}